\documentclass[11pt]{article}
\usepackage[margin=1in]{geometry}
\usepackage{amsmath,amssymb,amsthm}
\usepackage{graphicx,booktabs,subcaption,enumitem}
\usepackage[round,authoryear]{natbib}
\setcitestyle{aysep={}}
\usepackage[hidelinks]{hyperref}
\newtheorem{theorem}{Theorem}
\newtheorem{lemma}{Lemma}
\theoremstyle{definition}
\newtheorem{assumption}{Assumption}
\newtheorem{remark}{Remark}
\DeclareMathOperator*{\argmax}{argmax}

\DeclareMathOperator*{\argmin}{argmin}

\newcommand{\vx}{\mbox{\boldmath $x$}}

\newcommand{\vc}{\mbox{\boldmath $c$}}
\newcommand{\vd}{\mbox{\boldmath $d$}}
\newcommand{\ve}{\mbox{\boldmath $e$}}

\newcommand{\vr}{\mbox{\boldmath $r$}}

\newcommand{\vf}{\mbox{\boldmath $f$}}

\newcommand{\vz}{\mbox{\boldmath $z$}}
\newcommand{\vu}{\mbox{\boldmath $u$}}

\newcommand{\vv}{\mathbf{v}}

\newcommand{\vs}{\mbox{\boldmath $s$}}

\newcommand{\vbeta}{\mbox{\boldmath $\beta$}}

\newcommand{\vomega}{\mbox{\boldmath $\omega$}}
\newcommand{\vgamma}{\mbox{\boldmath $\gamma$}}

\newcommand{\veta}{\mbox{\boldmath $\eta$}}

\newcommand{\cL}{\mathcal{L}}

\newcommand{\E}{\mathbb{E}}

\newcommand{\PP}{\mathbb{P}}
\newcommand{\Pn}{\PP_n}

\newcommand{\Smallvbeta}{\boldsymbol{\scriptstyle\beta}}

\title{High-dimensional heterogeneous factor-augmented generalized linear regression models for multi-view data}
\author{Tianmei Niu \and Shan Luo\thanks{Corresponding author: \href{mailto:sluomath@sjtu.edu.cn}{sluomath@sjtu.edu.cn}.}}
\date{}
\begin{document}
\maketitle
\begin{center}
School of Mathematical Sciences, Shanghai Jiao Tong University\\
800 Dongchuan Road, Shanghai, 200240, China\\
Tianmei Niu: \href{mailto:niu_tm@sjtu.edu.cn}{niu\_tm@sjtu.edu.cn}
\end{center}

\begin{abstract}
High-dimensional multi-view data, characterized by high dimensionality and complex correlation structures both within and across views, pose significant challenges for integrative analysis. To address these issues, we propose a novel class of generalized linear models designed for the integrative analysis of such data.
Our approach decomposes the data into common latent factors, shared across all views, and view-specific latent factors. These factors are then integrated into a regression framework that is regularized using a group lasso penalty. This formulation simultaneously handles data integration, dimension reduction, and variable selection. Under spiked covariance and group sparsity conditions, we provide theoretical guarantees for the consistency of factor estimation, establish convergence rates for the regression coefficients, and conduct an excess risk analysis. The empirical performance of our method is validated through comprehensive simulation studies and applications to two benchmark datasets: the 3Source text dataset and the Cancer Genome Atlas breast cancer genomics data. The results demonstrate that our approach significantly outperforms existing single-view and non-grouped multi-view techniques in terms of both predictive accuracy and model interpretability.
\end{abstract}


\section{Introduction}
\label{introduc}

In the era of big data, we are witnessing an unprecedented explosion in the volume, variety, and complexity of information. Biomedical research exemplifies this trend, where a single patient's data may encompass comprehensive clinical records (including demographic information, medical history, pathology reports, and treatment details) alongside high-throughput omics measurements (spanning genomics, transcriptomics, proteomics, and metabolomics). Such diverse yet complementary datasets are collectively termed ``multi-view data'', as they capture distinct yet interconnected aspects of biological systems~\citep{li2018review}. Characteristically, these data originate from heterogeneous sources, exhibit varying statistical distributions, carry different semantic meanings, and contain multiple types of uncertainty and imprecision.

The analysis of multi-view data offers both tremendous opportunities and significant challenges. On one hand, integrating these diverse perspectives enables researchers to gain comprehensive insights into complex biological systems, facilitating advances in personalized medicine~\citep{nativio2020integrated}, drug development~\citep{ianevski2019prediction}, and therapeutic target identification~\citep{huang2020synthetic}. For instance, in Alzheimer's disease research, combining neuroimaging with genetic data has substantially improved prediction accuracy while reducing false negatives~\citep{bao2023integrative}. On the other hand, the inherent high-dimensionality, heterogeneity, and complexity of multi-view data~\citep{miao2021multi,boehm2022harnessing} present formidable obstacles to effective information extraction, demanding innovative analytical approaches. A central challenge in multi-view data analysis involves modeling the relationship between response variables and multi-view predictors. This task is complicated by several unique characteristics: (1) the high-dimensional nature of the data, where the number of variables often exceeds the sample size; and (2) the presence of complex correlation structures, both within and across views, as different measurements often capture related aspects of the same biological phenomena~\citep{lock2013joint}. These characteristics render many conventional high-dimensional methods~\citep{tibshirani1996regression} inadequate, as they typically assume limited correlations among predictors.

Factor analysis has emerged as a powerful tool for addressing these challenges. Originating in psychology~\citep{spearman1961general} and later adopted in economics~\citep{chen1986economic}, this dimension reduction technique effectively summarizes variation among correlated variables through a smaller set of latent factors. In biomedical applications, the Factor-Augmented Regression (FAR) model~\citep{fan2023bridging} has proven particularly valuable, combining factor analysis~\citep{stock2002forecasting,bai2006confidence} with regression to enhance both predictive accuracy and interpretability. The Factor-Augmented Sparse Linear Regression Model (FARM)~\citep{fan2024latent}, unifies dimension reduction and sparse regression while providing robust theoretical guarantees. Applications span diverse domains, from tax policy analysis~\citep{alam2024output} to portfolio optimization~\citep{shi2024enhanced}, with methodological innovations like FNETS~\citep{barigozzi2024fnets} addressing temporal dependencies in high-dimensional settings. Theoretical developments have further expanded the scope of factor-augmented models to multi-response regression, discriminant analysis, and risk assessment~\citep{bing2020adaptive,bing2023optimal,bing2024inference}. Recent work has addressed confounding adjustment~\citep{guo2022doubly}, GLM extensions~\citep{ouyang2023high}, and multiple testing corrections~\citep{sun2024decorrelating}. However, existing approaches overlook the heterogeneous nature of factors in multi-view data and cannot directly handle their unique group structures. While some methods address multi-view regression~\citep{Li2018general} or discriminant analysis~\citep{kan2015multi}, they fail to account for the fundamental distinction between common and view-specific factors that naturally emerge in multi-view settings.

Recent advances in multi-view data analysis have focused on matrix decomposition approaches, separating each view's data into: (1) a common low-rank component reflecting shared factors, (2) view-specific low-rank components, and (3) noise. Notable contributions include heterogeneous factor models that accommodate known group structures~\citep{shu2020d,shu2022d}, methods for joint and individual signal extraction~\citep{yuan2022double}, and approaches for uncovering latent group structures~\citep{zhang2023factor}. However, these methods are predominantly unsupervised, lacking the incorporation of response variables.

This paper introduces a novel \underline{h}igh-dimensional \underline{h}eterogeneous \underline{f}actor-\underline{a}ugmented GLM (HHFA-GLM) that explicitly addresses these limitations. Our approach decomposes multi-view data into view-common factors, view-specific factors, and covariate-specific factors, thereby capturing both shared and unique variations to enhance predictive performance.
By integrating two-level heterogeneous factor analysis with GLM  within a cohesive framework, our work makes three key contributions:
\begin{enumerate}[label=(\arabic*), leftmargin=*]
\item We introduce a novel ``Decompose-then-Regress'' paradigm that explicitly separates view-common, view-specific and covariate-specific latent structures prior to performing regression. This structural denoising substantially enhances predictive robustness compared to conventional multi-view Lasso methods, which regress directly on noisy and potentially highly correlated features.
\item We provide the first theoretical analysis for the Group Lasso GLM when covariates are unobserved and instead estimated via multi-view factor models. We prove that the downstream estimation error is dominated by the factor recovery rate $\epsilon_n$, thereby validating the two-step procedure in a high-dimensional setting.
\item Moving beyond standard subspace consistency results, we derive a novel bound on the excess risk. We show theoretically that as long as the estimated factor projection matrix converges at the rate $O_p(1/\sqrt{n})$, the downstream prediction risk remains controlled, bridging unsupervised factor estimation theory and supervised prediction guarantees.
\end{enumerate}

The remainder of this paper is structured as follows: Section \ref{model} presents our proposed model, while Section \ref{methodo} details the associated methodology. The theoretical underpinnings of our approach are elucidated in Section \ref{theory}. We then provide an extensive numerical study, with the results reported in Section \ref{simu}. Finally, a real-data application is presented in Section \ref{real} to demonstrate the practical utility of our methods. We present our concluding remarks and discuss avenues for future research in Section \ref{discussion}.

We now establish some notation. For a real matrix $\mathbf{M} = (M_{ij})_{1 \leq i \leq n, 1 \leq j \leq p}$, let $\sigma_\ell(\mathbf{M})$ denote its $\ell$th largest singular value and $\lambda_\ell(\mathbf{M})$ its $\ell$th largest eigenvalue (when $p = n$). Its spectral, Frobenius and matrix $\ell_\infty$ are defined respectively as $\lVert \mathbf{M} \rVert_2 = \sigma_1(\mathbf{M})$, $\lVert \mathbf{M} \rVert_F = (\sum_{i=1}^n \sum_{j=1}^p M_{ij}^2 )^{1/2}$, and $\lVert \mathbf{M} \rVert_\infty = \max_{1 \leq i \leq p} \sum_{j=1}^n |M_{ij}|$. For a vector $\mathbf{v}=(v_1,\ldots,v_m)^\top \in \mathbb{R}^m$, the Euclidean norm is $\|\vv\|_2 = (\sum_{i=1}^m v_i^2)^{1/2}$. Given a partition $\{G_g\}_{g=1}^G$ of $\{1,\ldots,p\}$, the group-Lasso (GL) norm is $\|\vv\|_{\mathrm{GL}} = \sum_{g=1}^G \|\vv_{G_g}\|_2$, where $\vv_{G_g}=(v_i)_{i\in G_g}$ is the subvector indexed by group $G_g$. We denote the $j$-th entry of a vector $\vv$ by $v_j$, and a subvector with indices from $S$ by $\vv_{S}$.
The row-wise concatenation of matrices $\mathbf{M}_1, \ldots, \mathbf{M}_N$ with the same number of columns is written as $[\mathbf{M}_1; \ldots; \mathbf{M}_N] = [\mathbf{M}_1^\top, \ldots, \mathbf{M}_N^\top]^\top$. For two positive sequences {$a_n$} and {$b_n$}, we write $a_n \asymp b_n$ if $a_n = O(b_n)$ and $b_n = O(a_n)$, and denote $a_n \lesssim_p b_n$ if $a_n = O_p(b_n)$. Throughout this paper, all asymptotic statements are to be interpreted as $n \to \infty$. For a positive integer $p$, $\mathbb{O}(p)$ denotes the collection of all $p$-dimensional orthogonal matrices. The $p$-dimensional identity matrix is denoted by $\mathbf{I}_p$, and $\mathbf{0}$ represents a general zero matrix.

\section{Model}
\label{model}

Given independent observations from $(y,\vx)$ where $y\in\mathbb{R}$ is the response variable,
$\vx = (\vx_1^{\top}, \vx_2^{\top}, \ldots, \vx_K^{\top})^{\top}$ is the covariate vector from $K$ views, $\vx_k\in \mathbb{R}^{p_k}$. The latent model for multi-view high-dimensional $\vx$ is described as follows:
\begin{equation}
\label{multiviewFA}
\vx_k = \vc_k + \vd_k = \mathbf{A}_k \vc + \vd_k, \quad k = 1, \ldots, K,
\end{equation}
where $\vc \in \mathbb{R}^{r_0}$ is the latent common factor shared by the $K$ views, and $\mathbf{A}_k \in \mathbb{R}^{p_k \times r_0}$ is the projection matrix corresponding to the $k$th view. For the idiosyncratic distinctive-source vector $\vd_k \in \mathbb{R}^{p_k}$, it is assumed to follow the following orthogonal factor model:
\begin{equation}
\label{eachviewFA}
\vd_k = \mathbf{B}_k \vu_k + \ve_k, \quad k = 1, \ldots, K,
\end{equation}
where $\ve_k \in \mathbb{R}^{p_k}$ is the noise, $\mathbf{B}_k \in \mathbb{R}^{p_k \times r_k}$ is the loading matrix corresponding to the $k$th view, and $\vu_k \in \mathbb{R}^{r_k}$ is the low-dimensional latent factor capturing the characteristics of the distinctive-source vector. In matrix notation, the model can be reorganized as:
\[
\vx = \begin{pmatrix}
\vx_1 \\
\vx_2 \\
\vdots \\
\vx_K
\end{pmatrix} = \begin{pmatrix}
\mathbf{A}_1  \\
\mathbf{A}_2  \\
\vdots \\
 \mathbf{A}_K
\end{pmatrix} \vc + \begin{pmatrix}
\mathbf{B}_1 & \mathbf{0} & \dots & \mathbf{0} \\
\mathbf{0} & \mathbf{B}_2 & \dots & \mathbf{0} \\
\vdots & \vdots & \ddots & \vdots \\
\mathbf{0} & \mathbf{0} & \dots & \mathbf{B}_K
\end{pmatrix} \begin{pmatrix}
\vu_1 \\
\vu_2 \\
\vdots \\
\vu_K
\end{pmatrix} + \begin{pmatrix}
\ve_1 \\
\ve_2 \\
\vdots \\
\ve_K
\end{pmatrix}.
\]
Assume that $y$ has a density function
\begin{equation*}
\label{factorGLM1}
f(y, \theta, \psi) = \exp\left\{ \dfrac{y \theta- b(\theta)}{a(\psi)} + h(y, \psi) \right\},
\end{equation*}
where $a(\cdot)$, $b(\cdot)$, and $h(\cdot)$ are specific functions. Denote
\[
\vz = \left[ \vc^\top, \vu_1^\top, \dots, \vu_K^\top \right]^\top \in \mathbb{R}^r,\;\text{with}\;\; r=r_0+\sum_kr_k
\]
the response $y$ is related to $\vx$ through the relationship:
\begin{equation*}
\label{factorGLM2}
\eta = \vz^{\top}\vbeta, \;\mu = \mathbb{E}[y | \vx] = b^{\prime}(\theta)=g(\eta),
\end{equation*}
where $g$ is a monotone function known as the link function, $\vbeta=(\vbeta_{\vc}^{\top},\{\vgamma_k^{\top}\}_{k=1}^K)^{\top}$, $\vbeta_{\vc} \in \mathbb{R}^{r_0}$ represents the regression coefficient vector associated with the common factor, and $\vgamma_k \in \mathbb{R}^{r_k}$ denotes the regression coefficient vector associated with the $k$-th view-specific factor. Here, we assume the canonical link function, i.e., $ \eta = \theta$.

Let $ f_{\Smallvbeta}(y \mid \vz)$ be the conditional density function of $y$ given $\vz$. Following \cite{mourtada2022}, we define the predictor function class as the set of conditional density functions parameterized by $\vbeta \in \mathbb{R}^r$ as follows:
\begin{equation*}
\mathcal{F}_B = \left\{ f_{\Smallvbeta}(y \mid \vz) : \vbeta \in \mathbb{R}^r,\|\vbeta\|_{GL} \le B\right\},
\end{equation*}
For any predictor function $ f_{\Smallvbeta}: \mathbb{R}^r \to \mathbb{R} \in \mathcal{F}_B$, the estimation procedure minimizes the sample version of
\[
\cL(\vbeta;(\vz,y)) \;=\; -\,y\,\vbeta^\top\vz \;+\; b(\beta^\top\vz).
\]
Let $\vbeta_0$ be the true value of $\vbeta$, the corresponding risk is $R(f_{\Smallvbeta}) = \mathbb{E}_{\Smallvbeta_0}\left[\cL(\vbeta; \{\vz,y\})\right],$ where the expectation is taken with respect to the true distribution of $(\vz, y)$.

Note that $\vz$ is not observable, given a sample $\{(\vx_i,y_i)\}_{i=1}^n$, let
\[
\widehat{\vz}_i = \left[ \widehat{\vc}_i^\top, \widehat{\vu}_{i1}^\top, \dots, \widehat{\vu}_{iK}^\top \right]^\top,
\]
represent the estimated factor features, with the estimation detailed in Section \ref{methodo}. In matrix notation, let $\mathbf{X}_k \in \mathbb{R}^{n \times p_k}$ be the data matrix for the $k$-th view, where the $i$-th row is $\vx_{ik}^\top$. Similarly, let $\mathbf{C} \in \mathbb{R}^{n \times r_0}$ and $\mathbf{U}_k \in \mathbb{R}^{n \times r_k}$ be the matrices containing the common and specific factors, respectively. Let $\mathbf{Z}=[\mathbf{C},\ \mathbf{U}_1,\ldots,\mathbf{U}_K\,]\in\mathbb{R}^{n\times r}$,
$\widehat{\mathbf{Z}}=[\,\widehat{\mathbf{C}},\ \widehat{\mathbf{U}}_1,\ldots,\widehat{\mathbf{U}}_K\,]$, and $\mathbf{y}=(y_1,y_2,\ldots,y_n)^{\top}$. Denote
$$
\Pn\cL(\beta;({\mathbf{Z}},\mathbf{y}))=\dfrac{1}{n}\sum_{i=1}^n\!\cL(\vbeta;\{\vz_i,y_i\}),\;
\Pn\cL(\beta;({\widehat{\mathbf{Z}}},\mathbf{y}))=\dfrac{1}{n}\sum_{i=1}^n\!\cL(\vbeta;\{\widehat{\vz}_i,y_i\}).
$$
Given the inner structure and dimensionality of $\vz$, we consider a group Lasso penalized version of the empirical risk minimizer, defined as
\begin{equation*}
f_{\widehat{{\Smallvbeta}}_\lambda} = \argmin_{f_{\Smallvbeta} \in \mathcal{F}_B} \left(  \Pn\cL(\vbeta;({\widehat{\mathbf{Z}}},\mathbf{y})))+\lambda\|\vbeta\|_{GL}  \right),
\end{equation*}
then $f_{\widehat{{\Smallvbeta}}_\lambda}  = f_{\widehat{\Smallvbeta}_\lambda} (y \mid  \widehat{\vz})$ where
\begin{equation}\label{eq:theory-factor}
  \widehat{\vbeta}_{\lambda} = \argmin_{\Smallvbeta\in \mathbb{R}^r} \left( \Pn\cL(\beta;({\widehat{\mathbf{Z}}},\mathbf{y})))+\lambda\|\vbeta\|_{GL} \right).
\end{equation}

\section{Estimating heterogeneous factors}
\label{methodo}

The statistical properties of estimated heterogeneous factors $\widehat{\vc}\in \mathbb{R}^{r_0}$ and $\widehat{\vu}_k \in \mathbb{R}^{r_k}$ determine the consistency of $\widehat{\vbeta}_{\lambda}$ in \eqref{eq:theory-factor}. As we will demonstrate in Section \ref{theory}, if
\begin{equation}\label{eq:int-mat}
\frac{1}{n}\big\|\widehat{\mathbf{Z} }\widehat{\mathbf{Z} }^\top - \mathbf{Z}\mathbf{Z}^\top\big\|_F
= O_p(\sqrt{r}\epsilon_n),
\end{equation}
holds for $\epsilon_n=o_p(1)$, then the consistency of the estimator $\widehat{\vbeta}_{\lambda} $ can be established, along with
a convergence rate for the excess risk. For an orthogonal matrix $\mathcal{T}$, we observe that
\[
\frac{1}{n} \big\| \widehat{\mathbf{Z}}\widehat{\mathbf{Z}}^\top - \mathbf{Z}\mathbf{Z}^\top \big\|_F
\leq \frac{2}{n} \|\mathbf{Z}\|_2 \|\widehat{\mathbf{Z}} - \mathbf{Z}\mathcal{T}^\top\|_F + \frac{1}{n} \|\widehat{\mathbf{Z}} - \mathbf{Z}\mathcal{T}^\top\|_F^2.
\]
Given that $\|\mathbf{Z}\|_2=O_p(\sqrt{n})$ and $\epsilon_n=o_p(1)$, \eqref{eq:int-mat} is satisfied if there exists an orthogonal matrix $\mathcal{T}$ such that $\|\widehat{\mathbf{Z}} - \mathbf{Z}\mathcal{T}^\top\|_F=O_p(\sqrt{nr}\epsilon_n)$.

In what follows, we demonstrate that condition \eqref{eq:int-mat} can be satisfied by leveraging techniques adapted from the decomposition-based generalized canonical correlation analysis (D-GCCA) \citep{shu2022d}, the aggregated projection method (APM) \citep{hu2025aggregated}, and the latent analysis through spectral training (LAST) \citep{mauri2025spectral}. While our factor estimation strategy is inspired by established techniques, their direct application is precluded by fundamental structural differences, requiring significant and specific methodological innovations. Our key contributions are threefold, each addressing a distinct gap in the existing literature, and are unified under a novel theoretical framework. (1)First, we extend and reformulate D-GCCA. Unlike its original purpose for canonical correlation analysis, which extracts correlated subspaces without reconstructing latent factors. We develop a novel two-stage reconstruction procedure to explicitly build the latent factor matrices ($\widehat{\mathbf{C}}$ and $\widehat{\mathbf{U}}_k$) necessary for constructing the regression design matrix. (2) Second, we reinterpret and adapt APM. While APM is designed for panel data with temporal or cross-sectional units, we
repurpose its aggregated projection philosophy to manage view heterogeneity in multi-view data. Here, we treat views as cross-sections but fundamentally address divergent feature spaces, moving beyond concerns of time-series stationarity. (3) Third, we reorient the spectral approach of LAST. Whereas LAST integrates multi-study data (different samples, similar features), we solve the dual problem of multi-view learning (same samples, different features). Accordingly, we adapt its spectral training to align high-dimensional feature spaces across views, rather than aligning sample spaces across studies.

Crucially, our principal novelty lies beyond these structural adaptations. We introduce a unified theoretical framework that rigorously quantifies, for the first time, how factor estimation errors from these diverse methods propagate to affect regression parameter consistency and the convergence rate of the excess risk. This theoretical synthesis provides a cohesive understanding of the performance guarantees in our adapted methodology.

\subsection{Adapted D-GCCA}

Suppose the data follows a low-rank plus noise structure factor model     \begin{equation}
\label{multiviewFAsample}
\mathbf{X}_k=\mathbf{S}_k+\mathbf{E}_k=\mathbf{F}_k\mathbf{H}_k^{\top}+\mathbf{E}_k
\end{equation}
where $\mathbf{S}_k \in\mathbb{R}^{n\times p_k}$ is the signal matrix, $\mathbf{H}_k\in\mathbb{R}^{p_k\times(r_k')}$ is deterministic, and $\mathbf{F}_k\in\mathbb{R}^{n\times(r_k')}$. The rows of $\mathbf{F}_k$ and the noise matrix $\mathbf{E}_k$ are $n$ independent copies of $\boldsymbol{f}_k^{\top}$ and $\boldsymbol{e}_k^{\top}$, respectively, D-GCCA assumes $\operatorname{cov}(\boldsymbol{f}_k,\boldsymbol{e}_k)=\mathbf{0}$. Furthermore, the stacked matrix $\mathbf{F}=[\,\mathbf{F}_1,\ldots,\mathbf{F}_K\,]\in\mathbb{R}^{n\times(\sum_kr_k')}$ has independent rows.

From the observed data $\mathbf{X}_k$, a signal matrix
$\widehat{\mathbf{S}}_k$ is obtained by rank–$\widehat{r}_k'$ truncated SVD, where $\widehat{r}_k'$ is selected by the edge distribution method \citep{onatski2010determining}. The signal covariance matrix is then estimated and decomposed as:
\[
\widehat{\operatorname{cov}}(\vs_k) = \dfrac{1}{n}\widehat{\mathbf{S}}_{k}^{\top}\widehat{\mathbf{S}}_{k}
= \widehat{\mathbf{V}}_{s_k}\widehat{\boldsymbol{\Lambda}}_{s_k}\widehat{\mathbf{V}}_{s_k}^{\top},
\]
where $\widehat{\mathbf{V}}_{s_k} \in \mathbb{R}^{p_k \times \widehat{r}_k'}$ and $\widehat{\boldsymbol{\Lambda}}_{s_k} = \operatorname{diag}(\widehat{\lambda}_{k,1}, \ldots, \widehat{\lambda}_{k, \widehat{r}_k'}) > 0$. The factor scores for each view are computed and stacked:
\[
\widehat{\mathbf{F}}_k = \widehat{\mathbf{S}}_{k}\widehat{\mathbf{V}}_{s_k}\widehat{\boldsymbol{\Lambda}}_{s_k}^{-1/2} \in \mathbb{R}^{n \times \widehat{r}_k'},
\qquad
\widehat{\mathbf{F}} = \big[\widehat{\mathbf{F}}_1, \dots, \widehat{\mathbf{F}}_K\big] \in \mathbb{R}^{n \times (\sum_k \widehat{r}_k')}.
\]

Let $(\widehat{\lambda}_{\ell}, \widehat{\veta}_{\ell})$ denote the eigenpairs of $\widehat{\operatorname{cov}}(\vf) = n^{-1}\widehat{\mathbf{F}}^{\top}\widehat{\mathbf{F}}$. The eigenvectors $\widehat{\veta}_{\ell}$ define consensus directions in the stacked-factor space. Projecting the stacked factors onto each direction and scaling by the corresponding eigenvalue yields the consensus score vector
$
\widehat{\vomega}_{\ell} = \widehat{\lambda}_\ell^{-1/2}\,\widehat{\mathbf{F}}\,\widehat{\veta}_{\ell},
$
which has unit covariance matrix $\operatorname{cov}(\widehat{\vomega}_{\ell}) = I_n$.

Since these directions are identified only up to scale, D-GCCA introduces positive scaling coefficients $\widehat{\alpha}_{\ell}$ to calibrate the scores to the latent common sources' scale. These coefficients are estimated via an angle-thresholding selection step. Components with $\widehat{\alpha}_{\ell} > 0$ are retained, let $\widehat{\mathcal{I}}_0 \subseteq \{1, \ldots, \sum_k \widehat{r}_k'\}$ denote their index set, with $\widehat{r}_0 = |\widehat{\mathcal{I}}_0|$. The common-source matrix $\mathbf{C}$ is estimated as:
\begin{equation}
\label{formforhatC}
\widehat{\mathbf{C}} = \widehat{\mathbf{F}}\,\widehat{\mathbf{N}}\,\widehat{\mathbf{A}},\quad
\widehat{\mathbf{N}} = \big[\widehat{\veta}_{\ell}\big]_{\ell \in \widehat{\mathcal{I}}_0},\quad
\widehat{\mathbf{A}} = \operatorname{diag}\!\big(\widehat{\alpha}_{\ell}\widehat{\lambda}_\ell^{-1/2}\big)_{\ell \in \widehat{\mathcal{I}}_0}.
\end{equation}

For each view $k$, we extract the block $\widehat{\veta}_{k\ell}$ from the eigenvector $\widehat{\veta}_{\ell}$ and normalize it to obtain $\widehat{\boldsymbol{h}}_{k\ell} = \widehat{\veta}_{k\ell}/\|\widehat{\veta}_{k\ell}\|_2$ (with $\mathbf{0}/0=\mathbf{0}$), and let $\widehat{\mathbf{H}}_k=[\widehat{\boldsymbol{h}}_{k\ell}]_{\ell\in\widehat{\mathcal{I}}_0}$.
The loading matrix mapping the common scores $\widehat{\mathbf{C}}$ to view $k$ is estimated as:
\[
\widehat{\mathbf{A}}_k =
\widehat{\mathbf{V}}_{s_k}\widehat{\boldsymbol{\Lambda}}_{s_k}^{1/2} \widehat{\mathbf{H}}_k (\widehat{\mathbf{H}}_k^\top \widehat{\mathbf{H}}_k)^{\dagger}
\ \in\mathbb{R}^{p_k \times \widehat{r}_0},
\]
where $\dagger$ denotes the Moore–Penrose pseudoinverse. Denote $\widehat{\mathbf{C}}_k = \widehat{\mathbf{C}}\widehat{\mathbf{A}}_k^{\top}$ and the distinctive-source matrix $\widehat{\mathbf{D}}_k = \mathbf{X}_k - \widehat{\mathbf{C}}_k$.

To estimate $\vu_k$ in \eqref{eachviewFA}, we rewrite the model as $\mathbf{D}_k = \mathbf{U}_k \mathbf{B}_k^\top + \mathbf{E}_k$. We employ a plug-in PCA approach on $\widehat{\mathbf{D}}_k$. Specifically, let the SVD of the normalized matrix be $(\sqrt{n p_k})^{-1} \widehat{\mathbf{D}}_k = \sum_{j=1}^{p_k} \sigma_j(\widehat{\mathbf{D}}_k) \boldsymbol{m}_{j} \boldsymbol{v}_j^{\top}$. We determine $r_k$ via the eigenvalue ratio criterion $\widehat{r}_k = \argmax_{j \in \{1, \ldots, \bar{K}\}} \sigma_j(\widehat{\mathbf{D}}_k) / \sigma_{j+1}(\widehat{\mathbf{D}}_k)$, where $\bar{K} = \lfloor \min(n, p_k) / 2 \rfloor$. The distinctive factor estimator is then given by:
\begin{equation}
\label{DGCCAuk}
\widehat{\mathbf{U}}_k = \sqrt{n} \mathbf{M}_k, \;\; \text{where}\;\; \mathbf{M}_k = (\boldsymbol{m}_1, \ldots, \boldsymbol{m}_{\widehat{r}_k}).
\end{equation}
The following conditions are assumed for model \eqref{multiviewFAsample} and adapted from \cite{shu2022d}.
\begin{assumption} \label{factorassumption}
For $k=1,\dots,K$:
\begin{enumerate}[label=(\roman*), leftmargin=*]
  \item Let $\lambda_{k, 1}>\cdots>\lambda_{k, r_k}>\lambda_{k, r_k+1} \geq \cdots \geq \lambda_{k, p_k}>0$ be the eigenvalues of $\operatorname{cov}\left(\vx_k\right)$. There exist positive constants $\kappa_1, \kappa_2$ and $\epsilon_n$ independent with $K$, such that $\kappa_1 \leq \lambda_{k, \ell} \leq \kappa_2$ for $\ell>r_k$ and $\min _{\ell \leq r_k}\left(\lambda_{k, \ell}-\lambda_{k, \ell+1}\right) / \lambda_{k, \ell} \geq \epsilon_n$.
   \item Assume that $p_k>\kappa_0 n$ with a constant $\kappa_0>0$. When $n \rightarrow \infty$, assume $\lambda_{k, r_k} \rightarrow \infty$, $p_k /\left(n \lambda_{k, \ell}\right)$ is upper bounded for $\ell \leq r_k, \lambda_{k, 1} / \lambda_{k, r_k}$ is bounded from above and below, and $p_k^{1 / 2}(\log n)^{1 / \gamma_{k 2}}=o\left(\lambda_{k, r_k}\right)$ with $\gamma_{k 2}$ given in (v).
   \item The columns of $\boldsymbol{\Lambda}_{x_k}^{-1 / 2} \mathbf{V}_{x_k}^{\top} \mathbf{X}_k$ are independent copies of $\widetilde{\vx}_k=\boldsymbol{\Lambda}_{x_k}^{-1 / 2} \mathbf{V}_{x_k}^{\top} \vx_k$, where $\mathbf{V}_{x_k} \boldsymbol{\Lambda}_{x_k} \mathbf{V}_{x_k}^{\top}$ is the full SVD of $\operatorname{cov}\left(\vx_k\right)$ with $\boldsymbol{\Lambda}_{x_k}=\operatorname{diag}\left(\lambda_{k, 1}, \ldots, \lambda_{k, p_k}\right)$. The entries of $\widetilde{\vx}_k$ are independent with $\mathbb{E}\left[\widetilde{x}_{kj}\right]=0$,  $\operatorname{cov}\left(\widetilde{x}_{kj}\right)=1$, and  $$\sup _{q \geq 1} q^{-1 / 2}\left[\mathbb{E}\left[\left|\widetilde{x}_{kj}\right|^q\right]\right]^{1 / q} \leq \kappa_s$$ with a constant $\kappa_s>0$ for all $j \leq p_k$.
  \item The matrix $\mathbf{H}_k^{\top} \mathbf{H}_k$ is diagonal. For all $i \leq p_k$ and $\ell \leq r_k$, the $i,\ell$-th entry of $\mathbf{H}_k$ satisfies $\left|\mathbf{H}_{k,i\ell}\right| \leq \kappa_H\left(\lambda_{k, \ell} / p_k\right)^{1 / 2}$ with a constant $\kappa_H>0$.
\item Denote $\boldsymbol{e}_k=\left(e_{k, 1}, \ldots, e_{k, p_k}\right)^{\top}$ and $\boldsymbol{f}_k=\left(f_{k, 1}, \ldots, f_{k, r_k'}\right)^{\top}$. Let $\left\|\operatorname{cov}\left(\boldsymbol{e}_k\right)\right\|_{\infty}<\zeta$ with a constant $\zeta>0$. For all $i \leq p_k$ and $\ell \leq r_k$, there exist positive constants $\gamma_{k 1}, \gamma_{k 2}, b_{k 1}$ and $b_{k 2}$ such that for $t>0, P\left(\left|e_{k, i}\right|>t\right) \leq \exp \left\{-\left(t / b_{k 1}\right)^{\gamma_{k 1}}\right\}$ and $P\left(\left|f_{k, \ell}\right|>t\right) \leq$ $\exp \left\{-\left(t / b_{k 2}\right)^{\gamma_{k 2}}\right\}$.
\end{enumerate}
\end{assumption}

Denote $\epsilon_n = 1/\sqrt{n} + \sum_{k=1}^K \sqrt{ \log p_k /( n  \mathrm{SNR}_k) }$, where the signal-to-noise ratio satisfies $$\lambda_1( \operatorname{cov}(\boldsymbol{s}_k)) /p_k
\asymp \operatorname{tr}( \operatorname{cov}(\boldsymbol{s}_k) )/\operatorname{tr}( \operatorname{cov}(\boldsymbol{e}_k) )
= \mathrm{SNR}_k.$$

We have the following theoretical guarantees for the adapted DGCCA estimator.
\begin{theorem}\label{DGCCA_consistency}
Under Assumption \ref{factorassumption}, and for each view $k = 1, \dots, K$, assume
 $\mathcal{I}_0 \neq \emptyset$, the eigenvalues
$\left\{ \lambda_\ell ( \operatorname{cov}(\boldsymbol{f}) ) \right\}_{\ell=1}^{L}$ are distinct, and the true
$\left\{ r_0, \left\{ r_k \right\}_{k=1}^K,\left\{ r_k^{\prime} \right\}_{k=1}^K, \left\{
\operatorname{sign}(\alpha_{\ell}) \right\}_{\ell \in \widehat{\mathcal{I}}_0} \right\}$ are given.
Then, the D-GCCA common source matrix estimator $\widehat{\mathbf{C}}$ in \eqref{formforhatC} satisfies:
\begin{equation}
\label{DGCCAcommon}
 \frac{1}{\sqrt{n}} \left\|\widehat{\mathbf{C}}-\mathbf{C}\right\|_F= O_p(\epsilon_n).
\end{equation}
 Furthermore, assume that $\mathbf{D}_k$ satisfies the low-rank factor model in \eqref{eachviewFA}. Assume the top $r_k$ eigenvalues of  \;$\mathbf{\Sigma}_k = (n p_k)^{-1} \mathbf{D}_k^\top \mathbf{D}_k$ are distinct and bounded away from zero, that is $\delta_k = \lambda_{k,\ell}(\mathbf{\Sigma}_k) - \lambda_{k,\ell+1}(\mathbf{\Sigma}_k)  \ge \delta > 0$ for $\ell=1,\dots,r_k$. Let $\widehat{\mathbf{U}}_k \in \mathbb{R}^{n \times r_k}$ be defined in \eqref{DGCCAuk}, then there exists an orthogonal matrix $\mathbf{T}_k \in \mathbb{O}(r_k)$ such that:
\begin{equation}
\label{DGCCAdistinct}
\frac{1}{\sqrt{n}}\|\widehat{\mathbf{U}}_k - \mathbf{U}_k \mathbf{T}_k^\top\|_F = \mathcal{O}_P\left(  \dfrac{\sqrt{r_k}\epsilon_n}{\delta} \right).
\end{equation}
Consequently, let
$\mathcal{T}=\mathrm{diag}(\mathbf{I}_{r_0},\mathbf{T}_1,\ldots,\mathbf{T}_K)$,
then we have

\begin{equation}
\label{DGCCAXconsistency}
\frac{1}{\sqrt{n}}\big\|\widehat{\mathbf{Z} }-\mathbf{Z} \,\mathcal{T}^\top\big\|_F
= \mathcal O_P\!\Big(\sqrt{r_0}\,\epsilon_n\ +\ \dfrac{\sqrt{r}}{\delta}\epsilon_n\,
\Big)\asymp \mathcal O_P\!\Big(\sqrt{r}\,\epsilon_n\Big)
\end{equation}
\end{theorem}

\begin{remark}
\label{rem:col_norm}
While \eqref{DGCCAXconsistency} provides the bound for the Frobenius norm, the column-wise estimation error is uniform across dimensions. Specifically, the estimation error for any single column $j$ satisfies:
\[
\frac{1}{\sqrt{n}} \|\widehat{\vz}_j - (\mathbf{Z}\mathcal{T}^\top)_j\|_2 = O_p(\epsilon_n).
\]
This implies that the maximum column-wise error $\|\sqrt{n^{-1}}(\widehat{\mathbf{Z}} - \mathbf{Z}\mathcal{T}^\top)\|_{GL^\ast}$ scales with $\epsilon_n$, independent of $\sqrt{r}$. This property is crucial for bounding the gradient noise in high-dimensional regression.
\end{remark}

\subsection{Adapted APM}
\label{sec:model}

Inspired by the APM in \cite{hu2025aggregated}, we first extract the common factors by aggregating information across views. Then, we estimate the view-specific factors from the residuals after removing the common signal via projection. the estimators of $r_0$ and $r_k$, denoted by $\hat{r}_0$ and $\hat{r}_k$, can be obtained using the information criterion in \cite{hu2025aggregated}.

For each view $k=1,\ldots,K$, we compute the SVD of $\mathbf{X}_k$ and retain the left singular vectors corresponding to the $\hat{t}_k = \hat{r}_0 + \hat{r}_k$ largest singular values, denoted as $\widehat{\mathbf{L}}_k \in \mathbb{R}^{n \times \hat{t}_k}$. The estimated projection matrix onto the $k$-th view's signal subspace is given by:
$
\widehat{\mathbf{P}}_k =  \widehat{\mathbf{L}}_k (\widehat{\mathbf{L}}_k^\top \widehat{\mathbf{L}}_k)^{-1} \widehat{\mathbf{L}}_k^\top.
$
To separate the common signal from the view-specific variations, we construct the aggregated projection matrix $\widehat{\mathbf{\Psi}}$ by averaging the individual projection matrices:
$
\widehat{\mathbf{\Psi}} = K^{-1} \sum_{k=1}^K \widehat{\mathbf{P}}_k.
$
We then perform the eigen-decomposition of $\widehat{\mathbf{\Psi}}$. Let $\widehat{\mathbf{v}}_1, \ldots, \widehat{\mathbf{v}}_{\hat{r}_0}$ denote the eigenvectors corresponding to the $\hat{r}_0$ largest eigenvalues. These eigenvectors span the estimated common factor space. The common factor matrix estimator is obtained by scaling these eigenvectors:
\begin{equation}
\label{APMcommonEST}
\widehat{\mathbf{C}} = \sqrt{n} \left[ \widehat{\mathbf{v}}_1, \ldots, \widehat{\mathbf{v}}_{r_0} \right] \in \mathbb{R}^{n \times \hat{r}_0}.
\end{equation}
The scaling factor $\sqrt{n}$ ensures that the standard identification condition $n^{-1}\widehat{\mathbf{C}}^\top \widehat{\mathbf{C}} = \mathbf{I}_{\hat{r}_0}$ is satisfied.

After identifying the common factors, we estimate the view-specific factors using a deflation approach. For each view $k$, we remove the estimated common signal from the observed data by projecting $\mathbf{X}_k$ onto the orthogonal complement of the estimated common space. Let $\mathbf{P}_{\widehat{\mathbf{C}}} = \widehat{\mathbf{C}}(\widehat{\mathbf{C}}^\top \widehat{\mathbf{C}})^{-1}\widehat{\mathbf{C}}^\top = n^{-1}\widehat{\mathbf{C}}\widehat{\mathbf{C}}^\top$. The residual matrix is computed as:
$
\widehat{\mathbf{D}}_k = (\mathbf{I}_n - \mathbf{P}_{\widehat{C}}) \mathbf{X}_k.
$
We then compute the SVD of $\widehat{\mathbf{D}}_k$ and extract the left singular vectors corresponding to the $\hat{r}_k$ largest singular values, denoted as $\widehat{\mathbf{L}}_k^{\perp} \in \mathbb{R}^{n \times \hat{r}_k}$. The estimator for the view-specific factors is given by:
\begin{equation}
\label{APMdistinctEST}
    \widehat{\mathbf{U}}_k = \sqrt{n} \widehat{\mathbf{L}}_k^{\perp}.
\end{equation}
The following conditions are assumed for model \eqref{multiviewFA} and \eqref{eachviewFA}, and adapted from \cite{hu2025aggregated}.
\begin{assumption}\label{ass:apm}
\hfill
\begin{enumerate}[label=(\roman*), leftmargin=*]
    \item
    The factors $\vc_i$ and $\vu_{ik}$ are i.i.d. with zero mean and bounded fourth moments. The covariances $\mathbb{E}[\vc_i \vc_i^\top]=\mathbf{I}_{r_0} $ and $\mathbb{E}[\vu_{ik} \vu_{ik}^\top]=\mathbf{I}_{r_k} $. Additionally, the factors satisfy
    $\mathbb{E}[\vc_i \vu_{ik}^\top] = \mathbf{0}.$

    \item
    The loadings have bounded norms. As $p_k \to \infty$, the Gram matrices converge to positive definite limits:
    \[
    p_k^{-1} \mathbf{A}_k^\top \mathbf{A}_k \to \mathbf{\Sigma}_{\mathbf{A}_k} \succ 0, \quad \text{and} \quad p_k^{-1} \mathbf{B}_k^\top \mathbf{B}_k \to \mathbf{\Sigma}_{\mathbf{B}_k} \succ 0.
    \]

    \item
    The errors $\ve_{ik}$ have zero mean, bounded eighth moments, and are independent of the latent factors. The covariance structure allows for weak correlation, satisfying the spectral norm bound:
    $\sup_{k} \|\mathbb{E}[\ve_{ik}\ve_{ik}^\top]\|_2 \le C < \infty.$

    \item
    Let $\mathbf{\Sigma}_{kh} = \lim_{n \to \infty} n^{-1} \mathbf{U}_k^\top \mathbf{U}_h$. Define the aggregated correlation matrix as: \[\mathbf{\Omega}_k = \frac{1}{K} \sum_{h=1}^K \mathbf{\Sigma}_{kk}^{-1/2} \mathbf{\Sigma}_{kh} \mathbf{\Sigma}_{hh}^{-1} \mathbf{\Sigma}_{hk} \mathbf{\Sigma}_{kk}^{-1/2}.\] There exists a constant $d \in (0, 1)$ such that:
    $\max_{1 \le k \le K} \|\mathbf{\Omega}_k\|_2 \le 1 - d.$
\end{enumerate}
\end{assumption}
Define the minimum signal strength parameter $\delta_n$ as:
\begin{equation*}
\label{eq:rate_delta}
\delta_n = \min \left\{ \sqrt{n}, \sqrt{p_1}, \ldots, \sqrt{p_K} \right\}.
\end{equation*}

We have the following theoretical guarantees for the adapted APM estimator.

\begin{theorem}
\label{thm:APM_convergence}
Let $p_{\min} = \min_{1 \le k \le K} p_k$. Suppose Assumption~\ref{ass:apm} holds, the true $\{r_0,\{r_k\}_{k=1}^K\}$ are given, $n \to \infty$ and $p_{\min} \to \infty$. Then the estimated common factor matrix $\widehat{\mathbf{C}}$ in \eqref{APMcommonEST} satisfies:
\begin{equation}
\label{APMCommon}
\frac{1}{\sqrt{n}} \bigl\| \widehat{\mathbf{C}} - \mathbf{C} \widetilde{\mathbf{C}} \bigr\|_{\mathrm{F}} = O_p(\delta_n^{-1}),
\end{equation}
where $\widetilde{\mathbf{C}} = (\mathbf{C}^\top \mathbf{C})^{-1} \mathbf{C}^\top \widehat{\mathbf{C}}$ is an $r_0 \times r_0$ rotation matrix.
Moreover, the estimated view-specific factors $\widehat{\mathbf{U}}_k$ in \eqref{APMdistinctEST} satisfy:
\begin{equation}
\label{APMSpecific}
\frac{1}{\sqrt{n}} \bigl\| \widehat{\mathbf{U}}_k - \mathbf{U}_k \widetilde{\mathbf{C}}_k \bigr\|_{\mathrm{F}} = O_p(\delta_n^{-1}),
\end{equation}
where $\widetilde{\mathbf{C}}_k$ is the specific rotation matrix for view $k$, defined analogously to $\widetilde{\mathbf{C}}$. Furthermore, there exist an orthogonal matrix
$\mathcal{T}=\mathrm{diag}(\mathbf{T},\mathbf{T}_1,\ldots,\mathbf{T}_K)$, with $\mathbf{T} \in \mathbb{O}(r_0)$ and $\mathbf{T}_k \in \mathbb{O}(r_k)$, we have:
\begin{equation}\label{apmconsistencyforall}
    \frac{1}{\sqrt{n}}\big\|\widehat{\mathbf{Z} }-\mathbf{Z} \,\mathcal{T}^\top\big\|_F
=O_p(\sqrt{K}\delta_n^{-1}).
\end{equation}

\end{theorem}

\subsection{Adapted LAST}
\label{sec2:model}

The model \eqref{multiviewFA} and \eqref{eachviewFA} can be written as:
\[
  \mathbf{X}_k = \mathbf{C} \mathbf{A}_k^\top + \mathbf{U}_k \mathbf{B}_k^\top + \mathbf{E}_k, \quad k=1,\ldots,K.
\]
To estimate the unobserved latent factor matrices $\mathbf{C}$ and $\{\mathbf{U}_k\}_{k=1}^K$, we employ a latent analysis through spectral training (LAST, \citealp{mauri2025spectral}) that exploits the consensus of row spaces across views. Denote $\hat{r}_0$ and $\hat{r}_k$ as the estimators for $r_0,r_k$, respectively \citep{lam2012}.

First, for each $k \in \{1,\dots, K\}$, we perform the SVD of the data matrix as
$
\mathbf{X}_k = \mathbf{L}_k \mathbf{\Lambda}_k \mathbf{R}_k^\top,
$
and retain the left singular vectors corresponding to the $\hat{t}_k = \hat{r}_0 + \hat{r}_k$ largest singular values, denoted by $\widehat{\mathbf{L}}_k \in \mathbb{R}^{n \times \hat{t}_k}$. Denote
$
\widehat{\mathbf{P}}_k = \widehat{\mathbf{L}}_k  (\widehat{\mathbf{L}}_k )^\top.
$
Next, we compute the empirical average of the projection matrices: $
\bar{\mathbf{P}}= K^{-1} \sum_{k=1}^K \widehat{\mathbf{P}}_k.$
Let $\bar{\mathbf{P}}= \mathbf{V} \mathbf{\Lambda} \mathbf{V}^\top$ be its eigendecomposition. Let $\mathbf{V}_c \in \mathbb{R}^{n \times \hat{r}_0}$ be the matrix of eigenvectors associated with the $\hat{r}_0$ largest eigenvalues. We define the estimator for the common factor projection and its orthogonal complement as:
$
\widehat{\mathbf{P}}_c = \mathbf{V}_c \mathbf{V}_c^\top, \;\widehat{\mathbf{Q}}_c = \mathbf{I}_n - \widehat{\mathbf{P}}_c.
$
With the common subspace identified, we proceed to estimate the view-specific factors. For each view $k$, we project the data onto the complement of the common space to obtain the residual matrix:
$
\widehat{\mathbf{D}}_k = \widehat{\mathbf{Q}}_c \mathbf{X}_k.
$
The view-specific factors are then estimated via the SVD of this residual. Let $\mathbf{L}_k^\perp \in \mathbb{R}^{n \times \hat{r}_k}$ be the matrix of left singular vectors corresponding to the leading $r_k$ singular values of $\widehat{\mathbf{D}}_k$. We set the estimated specific factor matrix as:
\begin{equation}\label{LAST-uk}
    \widehat{\mathbf{U}}_k = \sqrt{n}\, \mathbf{L}_k^\perp.
\end{equation}

Finally, to obtain a refined estimate of the common factors that utilizes information from all views simultaneously, we remove the estimated specific components from the original data. We compute the ``purified'' common component for each view as:
$
\widehat{\mathbf{X}}^{c}_k = (\mathbf{I}_n - \mathbf{L}_k^\perp (\mathbf{L}_k^\perp)^\top)\, \mathbf{X}_k,
$
and form the concatenated matrix:
$
\widehat{\mathbf{X}}^{c} = [\,\widehat{\mathbf{X}}^{c}_1 \; \cdots \; \widehat{\mathbf{X}}^{c}_K\,] \in \mathbb{R}^{n \times (\sum p_k)}.
$
Let $\widehat{\mathbf{X}}^{c} = \mathbf{L}^c \mathbf{S}^c (\mathbf{R}^{c})^\top$ be its SVD. The final estimator for the common factor matrix is given by:
\begin{equation}\label{LAST-c}
   \widehat{\mathbf{C}} = \sqrt{n}\, \mathbf{L}^c,
\end{equation}
where $\mathbf{L}^c \in \mathbb{R}^{n \times \hat{r}_0}$ corresponds to the leading $\hat{r}_0$ singular vectors.

The following assumptions are assumed for model \ref{multiviewFA} and \ref{eachviewFA}, and adapted from \cite{mauri2025spectral}.
\begin{assumption}\label{ass:mview-row}
For $k=1,\dots,K$:
\begin{enumerate}[label=(\roman*), leftmargin=*]
  \item
  The random vectors $(\vc_i, \vu_{i1}, \ldots, \vu_{iK}, \ve_{i1}, \ldots, \ve_{iK}),\; i=1,\ldots,n$,
  are independent and identically distributed with mean zero. The latent factors $(\vc_i, \vu_{i1}, \ldots, \vu_{iK})$ are independent of the noise $(\ve_{i1}, \ldots, \ve_{iK})$. For each view $k$, the noise covariance is diagonal: $ \operatorname{cov}(\ve_{ik}) = \mathbf{\Sigma}_k = \mathrm{diag}(\sigma_{k1}^2, \ldots, \sigma_{kp_k}^2).
  $
  \item
  Define the stacked loading matrix $\mathbf{A} \in \mathbb{R}^{(\sum_kp_k) \times r_0}$ and the block-diagonal specific loading matrix $\mathbf{B} \in \mathbb{R}^{(\sum_kp_k) \times (\sum_k r_k)}$ as:
  \[
    \mathbf{A} = (\mathbf{A}_1^\top, \ldots, \mathbf{A}_K^\top)^\top, \quad
    \mathbf{B} = \mathrm{blockdiag}(\mathbf{B}_1, \ldots, \mathbf{B}_K).
  \]
  The combined loading matrix $[\mathbf{A}, \mathbf{B}]$ has full column rank.

  \item
There exist constants $c_A > 0$ and $C_A < \infty$ such that
  \[
    \sigma_{r_0}(\mathbf{A}) \asymp \sqrt{r}, \qquad
    \max_{j,\ell} |\mathbf{A}_{j\ell}| \le C_A, \qquad
    \min_{j=1,\ldots,(\sum_kp_k)} \|\mathbf{a}_j\|_2^2 \ge c_A,
  \]
  where $\mathbf{a}_j^\top$ is the $j$-th row of $\mathbf{A}$.

  \item
  Let $\mathbf{V}_A \in \mathbb{R}^{(\sum_kp_k) \times r_0}$ be the matrix of left singular vectors of $\mathbf{A}$, and set $\mathbf{P}_A^\perp = \mathbf{I}_{\sum_kp_k} - \mathbf{V}_A \mathbf{V}_A^\top$. For each $k$, let $\widetilde{\mathbf{B}}_k \in \mathbb{R}^{(\sum_kp_k) \times r_k}$ denote the embedding of $\mathbf{B}_k$ into dimension $\sum_kp_k$. Define $\mathbf{\Gamma}_k = \mathbf{P}_A^\perp \widetilde{\mathbf{B}}_k$. There exist constants $c_B > 0$ and $C_B < \infty$ such that for all $k$:
  \[
    \sigma_{r_k}(\mathbf{\Gamma}_k) \asymp \sqrt{p_k}, \;\;
    \max_{j,\ell} |(\mathbf{B}_k)_{j\ell}| \le C_B, \;\;
    \min_{j} \|\mathbf{b}_{kj}\|_2^2 \ge c_B.
  \]

  \item
  For each $k$, let $\mathbf{V}_k^\perp \in \mathbb{R}^{(\sum_kp_k) \times r_k}$ be the matrix of left singular vectors of $\mathbf{\Gamma}_k$, and define the projection matrices $\mathbf{P}_{\Gamma_k} = \mathbf{V}_k^\perp (\mathbf{V}_k^\perp)^\top$. There exists a constant $\tau> 0$ such that, as $\sum_kp_k \to \infty$:
  \[
    \sigma_1\!\left( \frac{1}{K} \sum_{k=1}^K \mathbf{P}_{\Gamma_k} \right) \le 1 - \tau.
  \]

  \item
  There exist constants $0 < c_\sigma < C_\sigma < \infty$ such that $c_\sigma \le \sigma_{kj}^2 \le C_\sigma$ for all $k, j$.
\end{enumerate}
\end{assumption}
We have the following theoretical guarantees for the adapted LAST estimator.

\begin{theorem}
\label{LASTconsistency}
Suppose Assumption~\ref{ass:mview-row} holds and $n,\;p_{\min} \to \infty$, and the true $\{r_0,\{r_k\}_{k=1}^K\}$ are given. Then with probability tending to one, for each view $k=1,\ldots,K$ we have:
\begin{equation}
\label{LASTspecific}
\frac{1}{\sqrt{n}} \min_{\mathbf{T}_k \in \mathbb{O}(r_k)} \bigl\| \widehat{\mathbf{U}}_k - \mathbf{U}_k \mathbf{T}_k \bigr\|_{\mathrm{F}} \;\lesssim\; \frac{1}{\sqrt{n}} + \frac{1}{\sqrt{p_k}},
\end{equation}
and
\begin{equation}
\label{LASTcommon}
\frac{1}{\sqrt{n}} \min_{\mathbf{T} \in \mathbb{O}(r_0)}\bigl\| \widehat{\mathbf{C}} - \mathbf{C} \mathbf{T} \bigr\|_{\mathrm{F}} \;\lesssim\; \frac{1}{\sqrt{n}} + \frac{1}{\sqrt{r}},
\end{equation}
where $\widehat{\mathbf{U}}_k$ and $\widehat{\mathbf{C}}$ are the estimators obtained from \eqref{LAST-uk} and \eqref{LAST-c}.

Furthermore, let
$\mathcal{T}=\mathrm{diag}(\mathbf{T},\mathbf{T}_1,\ldots,\mathbf{T}_K)$. With the same $\delta_n$ in Theorem \ref{thm:APM_convergence}, we have
\begin{equation}
\label{LASTXmat}
\frac{1}{\sqrt{n}} \bigl\| \widehat{\mathbf{Z}} - \mathbf{Z} \mathcal{T}^\top \bigr\|_{\mathrm{F}} = O_p\bigl(\sqrt{K}\,\delta_n^{-1}\bigr).
\end{equation}
\end{theorem}

\section{Theoretical results}
\label{theory}

In this section, we present our main theoretical results, including the estimation consistency of $\widehat{\vbeta}_{\lambda}$ and the associated excess risk.

\begin{assumption} \label{ass:2}
Assume:
\begin{enumerate}[label=(\roman*), leftmargin=*]
\item $\lVert \vz\rVert_{2}\le R$ almost surely,
        for some constant $R>0$.
    \item The true model is $ \mathbb{E}[y | \vx] = b'(\vz^\top \vbeta_0) $, where $ \vbeta_0 = [{\vbeta_{c,0}}^\top, {\vgamma_{1,0}}^\top, \dots, {\vgamma_{K,0}}^\top]^\top \in \mathbb{R}^r $ is group-sparse with support $ S \subseteq \{0, 1, \dots, K\} $, with group 0 corresponding to $ \vbeta_c $, and $ q_{0n} = |S| $ is the number of nonzero groups. We further assume that $\|\vbeta_0\|_{GL} \le B$ for some constant $B >0$.
    \item The function $b:\mathbb R\to\mathbb R$ is three-times
        continuously differentiable and there exist constants
        $0<m\le L<\infty$ such that
        $
            m \;\le\; b''(\theta) \;\le\; L,
            \;\;\forall\,\theta\in \Theta.
        $
    \item $\Sigma_{\vz}=\E(\vz\vz^{\top})$ satisfies the Group Stability condition $\mbox{GS}(c_0,\varepsilon,\kappa)$, i.e,
      there exist constants $c_0\ge 1$, $\varepsilon> 0$, and $0<\kappa<1$ such that
      \[
      \vbeta^\top\Sigma_{\vz}\vbeta\ \ge\ \kappa\sum_{g\in S}\|\vbeta_{(g)}\|_2^2-\varepsilon,
      \;\; \forall\,\vbeta\in\mathcal{S}(c_0,\varepsilon)=
      \{\vbeta:\ \|\vbeta_{S^c}\|_{GL}\le c_0\|\vbeta_S\|_{GL}+\varepsilon\}.
      \]
\item For all $\vz$ with
    $\|\vz\|_2 \leq R$, the natural parameter
    $\theta = \boldsymbol{\beta}_0^\top \vz$ satisfies
    $\theta \in \text{Int}(\Theta),$
    where $\text{Int}(\Theta)$ denotes the interior of the natural parameter space $\Theta$.
\end{enumerate}
\end{assumption}

Assumptions~\ref{ass:2}(i)--\ref{ass:2}(iii) are standard regularity conditions that simplify the proofs and hold for a broad family of GLMs \citep{blazere2014oracle,mourtada2022}.
Assumption~\ref{ass:2}(iv) is a group restricted strong convexity condition, ensuring local strong convexity in a neighborhood of $\vbeta_0$ \citep{blazere2014oracle}.
Assumption~\ref{ass:2}(v) is the interior condition, which ensures that the conditional distribution is well-defined and that all moments of $Y$ are finite, with the moment bound $\mathbb{E}[|Y|^k] \leq k!C_{R,B}^k$ established in Lemma III.2 of \cite{blazere2014oracle} with a constant $C_{R,B}$ depends only on $R$ and $B$.

\begin{theorem}\label{betaconsistency}

Let $ \widehat{\vbeta}_{\lambda} $ be the estimator obtained from \eqref{eq:theory-factor}. Then, under \eqref{eq:int-mat} and Assumption \ref{ass:2}, and with $ \lambda \asymp (\sqrt{\log K/n} +\epsilon_n)$, we have
\[\|\widehat{\vbeta}_{\lambda} - \vbeta_0\|_2 = O_p\left(  q_{0n}\sqrt{\frac{\log K}{n}} + q_{0n}  \epsilon_n \right).\]
\end{theorem}

\begin{remark}
\label{rem:convergence_rate}
By employing the approximate factor model to handle highly correlated covariates, the problem is regularized into a well-posed low-dimensional structure, akin to the decorrelation philosophy discussed in \cite{fan2013large}.
We note that the leading term $O_p(q_{0n}\sqrt{\log K/n})$ in our bound scales linearly with the sparsity $q_{0n}$, whereas the minimax optimal rate for standard Group Lasso with observed design typically scales with $\sqrt{q_{0n}}$ \citep{lounici2011oracle}.
This slight relaxation arises because we adopt a \textit{weaker} Group Stability condition (restricted to the true support set $S$) rather than the full cone, to robustly accommodate the uncertainty in latent factor estimation.
Crucially, however, the total estimation error is dominated by the factor estimation term $\epsilon_n$ (typically $O(n^{-1/2})$). Therefore, this dependency on $q_{0n}$ versus $\sqrt{q_{0n}}$ does not alter the overall consistency order of the estimator in the high-dimensional regime.
\end{remark}

We define the excess risk of the estimator $\widehat{\vbeta}_\lambda$ by comparing its expected loss against the best possible population risk:
\begin{equation}\label{eq:excess_risk_def}
\mathcal{E}\!\left(f_{\widehat{\Smallvbeta}_\lambda}\right) :=
\mathbb{E}\!\left[\mathcal{L}\!\left(\widehat{\vbeta}_\lambda;\widehat{\vz}, y\right)\right]
-
\inf_{\Smallvbeta\in\mathbb{R}^r}\mathbb{E}\!\left[\mathcal{L}\!\left(\vbeta;\vz, y\right)\right].
\end{equation}
In our framework, unlike standard high-dimensional settings where predictors are observed directly \citep{buhlmann2011statistics}, the prediction phase relies on the estimated factors $\widehat{\vz}$ rather than the unobservable true latent factors $\vz$.

Under the well-specified model condition in Assumption~\ref{ass:2}, this infimum is attained at the true parameter $\vbeta_0$. Consequently, the excess risk simplifies to
\[
\mathcal{E}\!\left(f_{\widehat{\Smallvbeta}_\lambda}\right)
\;=\;
\mathbb{E}\!\left[
\mathcal{L}\!\left(\widehat{\vbeta}_\lambda;\widehat{\vz}, y\right)
-
\mathcal{L}\!\left(\vbeta_0;\vz, y\right)
\right],
\]
where the expectation is taken over the independent test sample $(\vz, y)$ and the factor estimation noise.

To facilitate the analysis, we decompose the excess risk into two distinct components: the input approximation error $T_1$ and the parameter estimation error $T_2$:
\begin{equation}\label{eq:risk_decomposition}
  \mathcal{E}(f_{\widehat{\Smallvbeta}_{\lambda}})
  \;=\;
  \underbrace{\mathbb{E} \left[ \mathcal{L}(\widehat{\vbeta}_{\lambda}; \widehat{\vz}, y) - \mathcal{L}(\widehat{\vbeta}_{\lambda}; \vz, y) \right]}_{T_1}
  \;+\;
  \underbrace{\mathbb{E} \left[ \mathcal{L}(\widehat{\vbeta}_{\lambda}; \vz, y) - \mathcal{L}(\vbeta_0; \vz, y) \right]}_{T_2}.
\end{equation}

The following lemma states that the loss function is Lipschitz continuous with respect to its input predictors. This property
can be used to control the impact of the factor estimation error $T_1$.

\begin{lemma}
\label{lemma:lipschitz}
Under Assumption \ref{ass:2}, for any $\vbeta$ in the feasible set ($\|\vbeta\|_{GL} \le B$) and any test point $(\vz, y)$, the loss function satisfies:
\[
|\cL(\vbeta; \widehat{\vz}, y) - \cL(\vbeta; \vz, y)| \le L_{\mathcal{L}}(\vz, y) \|\widehat{\vz} - \vz\|_2,
\]
where $L_{\mathcal{L}}(\vz, y)$ is a random variable with a bounded second moment: $\mathbb{E}[L_{\mathcal{L}}(\vz, y)^2] \le C_{Lip}^2 < \infty$.
\end{lemma}

As a consequence of Lemma \ref{lemma:lipschitz}, the term $T_1$ is directly controlled by the factor estimation error $\|\widehat{\vz} - \vz\|_2$. Furthermore, utilizing the smoothness implied by Assumption \ref{ass:2}(iii), the term $T_2$ is controlled by the quadratic form of the parameter error.

\begin{theorem}
\label{excessrisk}
Choose the regularization level $\lambda \asymp \sqrt{\log K/n} + \epsilon_n$.
Under Assumption \ref{ass:2} and \eqref{eq:int-mat}, we have the following bound for the practical excess risk:
\[
  \mathcal{E}(f_{\widehat{\Smallvbeta}_{\lambda}})
  \lesssim
  \epsilon_n + q_{0n}^2(\frac{ \log K}{n} +  \epsilon_n^2).
\]
\end{theorem}

\begin{remark}\label{rmk:3}
Theorem \ref{excessrisk} highlights a crucial decomposition of the excess risk. The term $O(q_{0n}\log K / n)$ corresponds to the fast convergence rate of the Group Lasso in ideal settings. However, the term $O(\epsilon_n)$, arising from the input approximation, typically scales as $O(n^{-1/2})$ or $O((\sum_kp_k)^{-1/2})$ in standard latent factor models (e.g., PCA-based estimation).
Since $n^{-1/2} \gg n^{-1}$ for large $n$, the overall convergence rate is effectively dominated by the factor estimation quality $\epsilon_n$.
This implies that while the sparse regression part is efficient, the predictive performance is ultimately bottlenecked by how accurately the latent structure can be recovered from the observed data.
\end{remark}

\section{Numerical study}
\label{simu}

In this section, we present extensive numerical results. The methods compared include: (1)the sparse group Lasso algorithm proposed in \cite{vincent2014sparse}, applied to $K$ groups of predictors $\vx_1, \ldots, \vx_K$ from $K$ views, denoted as SparseGLasso; (2) our proposed methods where the factor scores are estimated using the algorithms adapted from D-GCCA\citep{shu2022d},  APM \citep{hu2025aggregated}, and LAST \citep{mauri2025spectral}. They are abbreviated as HHFA-GLM-DGCCA, HHFA-GLM-APM, and HHFA-GLM-LAST, respectively. All computations were performed on a dedicated Windows workstation. The system is a Dell OptiPlex 7000 equipped with an Intel 12th Gen Core i7-12700 CPU (2.10 GHz, 12 cores, 20 logical processors) and 32.0 GB of system memory (4400 MT/s, DIMM). Computational costs are reported in seconds.

\subsection{Multi-logistic regression}
\label{multilogistic}

The data generating process for multi-logistic regression model is as follows:
\begin{itemize}
    \item[(1)] Set $n = 200$, $K = 5$, $(p_1,p_2,p_3,p_4,p_5)=(100,120,140,160,180)$, $r_0 = 5$, and $r_k = 4,\;k=1,\ldots,5$.
    \item[(2)] For each $k$, generate a matrix $M_k \in \mathbb{R}^{p_k \times p_k}$ with entries $M_k(i,j) = 0.5^{|i-j| + k}$. Performing SVD on $M_k$ yields orthonormal eigenvectors $\vr_1, \vr_2, \dots, \vr_{p_k}$, ordered by descending eigenvalues. We then define $\mathbf{A}_k = (\vr_1, \dots, \vr_{r_0})$ and $\mathbf{B}_k = (\vr_{r_0+1}, \dots, \vr_{r_0 + r_k})$.
    \item[(3)] The latent common factor $\vc$ and the view-specific factor $\vu_k$ are generated independently, with i.i.d. $N(0,1)$ entries. The noise $\ve_k$ also has i.i.d. entries, drawn from $N(0, \sigma_x^2)$.
\end{itemize}
Finally, the multi-logistic response $y$ is generated with three categories via $y=\argmax_j P(y = j \mid \eta_1,\ldots,\eta_3)$ where
 \[
  \eta_j = \vc^\top \vbeta_{0cj} + \sum_{k=1}^K \vu_k^\top \vgamma_{0kj} + \epsilon_j,\;   P(y = j \mid \eta_1,\ldots,\eta_3) = \dfrac{\exp(\eta_j)}{\sum_{j=1}^3 \exp(\eta_j)}, \quad j = 1, \ldots, 3.\]
Here, denote $\vbeta_{0j} =(\vbeta_{0cj}^\top,\vgamma_{01j}^\top,...,\vgamma_{05j}^\top)^\top$,the $i$-th entry of $\beta_{0ji} \sim N(0.5, 1)$, and all entries of $\vgamma_{03j}$ are set to zero. The noise terms are $\epsilon_j \sim N(0, \sigma_y^2)$.

The dataset is split into 70\% for training and 30\% for testing. Let $\hat{y}$ denote the predicted response after obtaining the estimated regression coefficients. Define
\[
\mbox{Accuracy}=\dfrac{\sum_{i=1}^{N_{\mbox{test}}}I(y_i=\hat{y}_i)}{N_{\mbox{test}}}
\]
and MSize denotes the number of predictors in the final regression model.Tables \ref{tab:MLR} and \ref{tab:MLR-2} report the average accuracy and MSize, with standard deviations given in parentheses, based on 100 replications. We also report the computation time (Time) in seconds.

For the multi-logistic regression setting, the following conclusions can be drawn: methods that incorporate both common and view-specific factors, namely, HHFA-GLM-DGCCA, HHFA-GLM-APM and HHFA-GLM-LAST, consistently achieve higher prediction accuracy than the SparseGLasso applied to raw predictors. As the noise level $\sigma_x$ increases, the accuracy of all methods declines, although the latent factor based approaches demonstrate greater robustness. While computationally more intensive, the latent factor methods remain feasible and scale reasonably with predictor dimension.

\subsection{Poisson regression}
\label{poissonreg}
The data settings are the same as Subsection \ref{multilogistic} except that
    \[
    \eta = \vbeta_{0c}^\top \vc + \sum_{k=1}^K \vgamma_{0k}^\top \vu_k + \epsilon, \;\;y \sim \operatorname{Poisson}(\exp(\eta)).
    \]
The coefficients for the common factor satisfy $\vbeta_{0ci} \sim N(0,1)$ for $i=1,\ldots,r_0$, while the view-specific coefficients $\vgamma_{0k}$ have entries drawn i.i.d $\sim N(0,1)$ for $i=1,\ldots,r_k$, and $\epsilon \sim N(0,\sigma_y^2)$.

The dataset is also split into 70\% for training and 30\% for testing.
For the test set, let $\hat{y}_i$ be the fitted response and $\bar{y}$ be the sample average of $y_i$, we recorded
\[
\text{MSE} = \dfrac{1}{n} \sum_{i=1}^{n} \left( \widehat{y}_i - y_i \right)^2, \quad
\text{MAE} = \dfrac{1}{n} \sum_{i=1}^{n} \left| \widehat{y}_i - y_i \right|, \quad
\]\[\text{Pseudo-}R^2 = 1 - \dfrac{\sum_{i=1}^{N_{\mbox{test}}} \log \mathbb{P}(y_i \mid \widehat{y}_i)}{\sum_{i=1}^{N_{\mbox{test}}} \log \mathbb{P}(y_i \mid \bar{y})}
\]
where $\log \mathbb{P}(y_i \mid \widehat{y}_i)=y_i\log(\widehat{y}_i)-\widehat{y}_i-\log(y_i!)$.

Tables \ref{tab:PS} and \ref{tab:PS-2} report the average values of MAE, MSE, and $\text{Pseudo-}R^2$, MSize, Time along with their standard deviations in parentheses, based on 100 replications.
For Poisson regression, the following observations can be made:  methods HHFA-GLM-DGCCA, HHFA-GLM-APM and HHFA-GLM-LAST consistently yield lower MAE and MSE than SparseGLasso. As the noise level increases, all methods exhibit performance degradation, though the latent factor methods demonstrate stronger robustness. The latent factor methods generally achieve lower MAE and MSE, reflecting better predictive performance. Higher pseudo-$R^2$ values further indicate better model fit for the latent factor methods.

\begin{table}[htbp]
\centering
\footnotesize
\setlength{\tabcolsep}{4pt}
\resizebox{0.8\textwidth}{!}{%
\begin{tabular}{c l c c c}
\toprule
$\sigma_x$ & Method
& Accuracy (std)
& MSize
& Time (s) \\
\midrule
0.0 & SparseGLasso  & 0.852 (0.050) & 554 (48) & 1689.9 \\
   & HHFA-GLM-DGCCA   & 0.858 (0.052) &  24 (2) &  343.1 \\
        & HHFA-GLM-APM     & 0.796 (0.064) &  25 (1) &  340.6 \\
          & HHFA-GLM-LAST   & 0.859 (0.054) &  24 (2) &  337.1 \\
\addlinespace
0.1 & SparseGLasso  & 0.790 (0.066) & 408 (39) & 1504.6 \\
 & HHFA-GLM-DGCCA   & 0.814 (0.053) &  21 (3) &  341.1 \\
    & HHFA-GLM-APM     & 0.789 (0.063) &  20 (3) &  339.6 \\
       & HHFA-GLM-LAST   & 0.817 (0.056) &  21 (3) &  335.9 \\
    \addlinespace
0.2 & SparseGLasso  & 0.745 (0.072) & 391 (66) & 1478.2 \\
   & HHFA-GLM-DGCCA   & 0.795 (0.054) &  22 (3) &  340.9 \\
      & HHFA-GLM-APM     & 0.759 (0.064) &  21 (3) &  338.9 \\
        & HHFA-GLM-LAST   & 0.797 (0.056) &  21 (3) &  335.4 \\
  \addlinespace
0.3 & SparseGLasso  & 0.696 (0.073) & 390 (120) & 1490.3 \\
   & HHFA-GLM-DGCCA   & 0.771 (0.056) &  22 (3) &  345.0 \\
       & HHFA-GLM-APM     & 0.736 (0.055) &  21 (3) &  343.0 \\
        & HHFA-GLM-LAST   & 0.769 (0.054) &  21 (3) &  340.8 \\
 \addlinespace
0.4 & SparseGLasso  & 0.655 (0.072) & 407 (174) & 1582.2 \\
   & HHFA-GLM-DGCCA   & 0.731 (0.064) &  22 (3) &  342.7 \\
        & HHFA-GLM-APM     & 0.712 (0.058) &  21 (3) &  340.8 \\
          & HHFA-GLM-LAST   & 0.735 (0.062) &  22 (3) &  336.0 \\
\bottomrule
\end{tabular}}
\caption{Averaged accuracy and model size with corresponding standard deviations in parentheses for multi-logistic regression and $\sigma_y = 0.1$.}\label{tab:MLR}
\end{table}

\begin{table}[htbp]
\centering
\footnotesize
\setlength{\tabcolsep}{4pt}
\resizebox{0.8\textwidth}{!}{%
\begin{tabular}{c l c c c}
\toprule
$\sigma_x$ & Method
& Accuracy (std)
& MSize
& Time (s) \\
\midrule
0.0 & SparseGLasso  & 0.858 (0.048) & 591 (80) & 1713.9 \\
   & HHFA-GLM-DGCCA   & 0.868 (0.044) &  25 (2) &  342.5 \\
        & HHFA-GLM-APM     & 0.805 (0.052) &  24 (2) &  352.5 \\
           & HHFA-GLM-LAST   & 0.870 (0.044) &  25 (2) &  347.9 \\
\addlinespace
0.1 & SparseGLasso  & 0.811 (0.066) & 418 (46) & 1538.7 \\
    & HHFA-GLM-DGCCA   & 0.830 (0.058) &  22 (3) &  351.0 \\
     & HHFA-GLM-APM     & 0.803 (0.051) &  22 (3) &  365.8 \\
     & HHFA-GLM-LAST   & 0.825 (0.056) &  21 (3) &  361.0 \\
  \addlinespace
0.2 & SparseGLasso  & 0.741 (0.079) & 393 (78) & 1498.9 \\
  & HHFA-GLM-DGCCA   & 0.805 (0.059) &  22 (3) &  342.9 \\
     & HHFA-GLM-APM     & 0.772 (0.051) &  22 (3) &  340.7 \\
      & HHFA-GLM-LAST   & 0.807 (0.056) &  22 (3) &  337.7 \\
  \addlinespace
0.3 & SparseGLasso  & 0.676 (0.096) & 351 (117) & 1465.3 \\
    & HHFA-GLM-DGCCA   & 0.772 (0.058) &  23 (3) &  339.9 \\
     & HHFA-GLM-APM     & 0.745 (0.053) &  22 (3) &  339.9 \\
    & HHFA-GLM-LAST   & 0.773 (0.056) &  22 (3) &  334.9 \\
   \addlinespace
0.4 & SparseGLasso  & 0.640 (0.093) & 370 (177) & 1509.1 \\
     & HHFA-GLM-DGCCA   & 0.734 (0.055) &  23 (3) &  353.2 \\
       & HHFA-GLM-APM     & 0.717 (0.053) &  22 (3) &  364.3 \\
        & HHFA-GLM-LAST   & 0.736 (0.056) &  22 (3) &  335.9 \\
 \bottomrule
\end{tabular}}
\caption{Averaged accuracy and model size with corresponding standard deviations in parentheses for multi-logistic regression and $\sigma_y = 0$.}\label{tab:MLR-2}
\end{table}

\begin{table}[htbp]
\centering
\footnotesize
\setlength{\tabcolsep}{4pt}
\resizebox{1\textwidth}{!}{%
\begin{tabular}{c l c c c c c}
\toprule
$\sigma_x$ & Method
& MAE
& MSE
& Pseudo-$R^2$
& Model size (std)
& Time (s) \\
\midrule
0.0 & SparseGLasso  & 1.519 & 14.646 & 0.63 & 444 (79) & 407.2 \\
& HHFA-GLM-DGCCA   & 1.370 & 10.229 & 0.66 &  21 ( 3) & 273.5 \\
     & HHFA-GLM-APM     & 1.849 & 24.492 & 0.56 &  20 ( 3) & 163.0 \\
    & HHFA-GLM-LAST   & 1.371 & 10.269 & 0.66 &  21 ( 3) & 173.7 \\
\addlinespace
0.1 & SparseGLasso  & 1.555 & 16.416 & 0.58 & 405 (26) & 426.4 \\
    & HHFA-GLM-DGCCA   & 1.401 &  9.594 & 0.62 &  21 ( 2) & 185.7 \\
    & HHFA-GLM-APM     & 1.734 & 17.588 & 0.53 &  23 ( 2) & 155.8 \\
    & HHFA-GLM-LAST   & 1.401 &  9.576 & 0.62 &  21 ( 2) & 175.7 \\
    \addlinespace
0.2 & SparseGLasso  & 1.876 & 24.003 & 0.46 & 394 (24) & 480.9 \\
    & HHFA-GLM-DGCCA   & 1.525 & 11.373 & 0.60 &  23 ( 2) & 180.7 \\
      & HHFA-GLM-APM     & 1.800 & 18.128 & 0.53 &  24 ( 2) & 170.0 \\
      & HHFA-GLM-LAST   & 1.526 & 11.396 & 0.60 &  23 ( 2) & 180.7 \\
  \addlinespace
0.3 & SparseGLasso  & 2.108 & 27.495 & 0.30 & 385 (36) & 458.8 \\
  & HHFA-GLM-DGCCA   & 1.657 & 13.066 & 0.52 &  23 ( 2) & 173.9 \\
    & HHFA-GLM-APM     & 1.910 & 21.719 & 0.46 &  23 ( 2) & 162.3 \\
    & HHFA-GLM-LAST   & 1.659 & 13.097 & 0.52 &  23 ( 2) & 174.0 \\
  \addlinespace
0.4 & SparseGLasso  & 2.456 & 31.236 & 0.15 & 337 (49) & 486.5 \\
     & HHFA-GLM-DGCCA   & 1.933 & 18.376 & 0.45 &  23 ( 3) & 172.5 \\
    & HHFA-GLM-APM     & 2.254 & 27.745 & 0.36 &  18 ( 7) & 150.7 \\
    & HHFA-GLM-LAST   & 1.943 & 18.572 & 0.45 &  23 ( 3) & 163.0 \\
    \bottomrule
\end{tabular}}
\caption{Averaged accuracy and model size with corresponding standard deviations in parentheses for Poisson regression and $\sigma_y = 0.1$.}\label{tab:PS}
\end{table}
\begin{table}[htbp]
\centering
\footnotesize
\setlength{\tabcolsep}{4pt}
\resizebox{1\textwidth}{!}{%
\begin{tabular}{c l c c c c c}
\toprule
$\sigma_x$ & Method
& MAE
& MSE
& Pseudo-$R^2$
& MSize
& Time (s) \\
\midrule
0.0 & SparseGLasso  & 1.671 & 22.046 & 0.58 & 415 (44) & 373.1 \\
   & HHFA-GLM-DGCCA   & 1.562 & 16.898 & 0.61 &  21 ( 2) & 161.3 \\
     & HHFA-GLM-APM     & 1.896 & 24.322 & 0.53 &  20 ( 3) & 153.1 \\
       & HHFA-GLM-LAST   & 1.563 & 16.909 & 0.61 &  21 ( 2) & 161.0 \\
   \addlinespace
0.1 & SparseGLasso  & 1.489 & 16.499 & 0.55 & 400 ( 0) & 404.8 \\
       & HHFA-GLM-DGCCA   & 1.233 &  9.364 & 0.60 &  17 ( 1) & 162.3 \\
    & HHFA-GLM-APM     & 1.607 & 19.108 & 0.49 &  23 ( 2) & 155.6 \\
    & HHFA-GLM-LAST   & 1.231 &  9.356 & 0.60 &  17 ( 1) & 163.4 \\
\addlinespace
0.2 & SparseGLasso  & 1.800 & 22.997 & 0.44 & 400 ( 0) & 423.2 \\
     & HHFA-GLM-DGCCA   & 1.375 & 10.978 & 0.58 &  18 ( 2) & 160.0 \\
    & HHFA-GLM-APM     & 1.691 & 18.999 & 0.48 &  23 ( 2) & 154.9 \\
     & HHFA-GLM-LAST   & 1.371 & 10.938 & 0.58 &  18 ( 2) & 163.5 \\
    \addlinespace
0.3 & SparseGLasso  & 2.041 & 28.034 & 0.31 & 398 (14) & 413.4 \\
  & HHFA-GLM-DGCCA   & 1.576 & 13.644 & 0.53 &  21 ( 3) & 163.0 \\
    & HHFA-GLM-APM     & 1.796 & 19.435 & 0.45 &  23 ( 2) & 161.6 \\
       & HHFA-GLM-LAST   & 1.572 & 13.589 & 0.53 &  21 ( 3) & 166.3 \\
    \addlinespace
0.4 & SparseGLasso  & 2.305 & 31.680 & 0.16 & 369 (46) & 830.0 \\
     & HHFA-GLM-DGCCA   & 1.825 & 17.247 & 0.47 &  22 ( 3) & 293.3 \\
      & HHFA-GLM-APM     & 1.989 & 21.860 & 0.41 &  22 ( 5) & 284.4 \\
     & HHFA-GLM-LAST   & 1.827 & 17.266 & 0.47 &  22 ( 3) & 292.7 \\
  \bottomrule
\end{tabular}}
\caption{Averaged accuracy and model size with corresponding standard deviations in parentheses for Poisson regression and $\sigma_y = 0$.}\label{tab:PS-2}
\end{table}

\subsection{Convergence analysis of the excess risk}
\label{excessriskGLMs}

In this subsection, we analyze the convergence rate of the excess risk through computational experiments in multi-logistic regression and Poisson regression. We follow the data settings in Subsections \ref{multilogistic} and \ref{poissonreg}, with the modifications that $K=3,\;(p_1,p_2,p_3) = (50,50,50),\;r_c = 2$ and $r_1=r_2=r_3= 1$. All factor entries are independently drawn from $\mathcal{N}(0, 1)$, and we set $\sigma_x=0.5$. The practical excess risk is calculated as:
\[
\mathcal{E}(f_{\widehat{\Smallvbeta}}) = \frac{1}{N_{\mbox{test}}} \sum_{i=1}^{N_{\mbox{test}}} \left[ \mathcal{L}(\widehat{\vbeta}; \widehat{\vz}_i, y_i) - \mathcal{L}(\vbeta_0; \vz_i, y_i) \right],
\]
where $\widehat{\vbeta}$ is the estimated coefficient vector.

In the case of multi-logistic regression,
\begin{eqnarray*}
\mathcal{E}_{\text{MLR}}(f_{\widehat{\Smallvbeta}})& =& \frac{1}{N_{\text{test}}} \sum_{i=1}^{N_{\text{test}}} \left[ -\log \left( \widehat{P}(y_i \mid \widehat{\vz}_i) \right) - \left( -\log \left( P_0(y_i \mid \vz_i) \right) \right) \right]\;\;\text{where}\\
\widehat{P}(y_i \mid \widehat{\vz}_i) &=& \frac{\exp(\widehat{\vbeta}_i^{\top} \widehat{\vz}_i)}{\sum_{j=1}^M \exp(\widehat{\vbeta}_j^{\top} \widehat{\vz}_i)},\;\;P_0(y_i \mid \vz_i) = \frac{\exp(\vbeta_{0i}^{\top} \vz_i)}{\sum_{j=1}^M \exp(\vbeta_{0j}^{\top} \vz_i)}.
\end{eqnarray*}

For Poisson regression,
\begin{eqnarray*}
\mathcal{E}_{\text{Poisson}}(f_{\widehat{\Smallvbeta}}) &=& \frac{1}{N_{\text{test}}} \sum_{i=1}^{N_{\text{test}}} \left[ \left( \widehat{\lambda}_i - y_i \log \widehat{\lambda}_i \right) - \left( \lambda_{0i} - y_i \log \lambda_{0i} \right) \right]\;\;\text{where}\\ \widehat{\eta}_i &=& \widehat{\vbeta}^\top \widehat{\vz}_i, \;\widehat{\lambda}_i = \exp(\widehat{\eta}_i), \;\eta_{0i} = \vbeta_0^\top \vz_i, \;\lambda_{0i} = \exp(\eta_{0i}).
\end{eqnarray*}

\begin{figure}
    \centering
    \begin{subfigure}[b]{0.48\linewidth}
        \includegraphics[width=\linewidth]{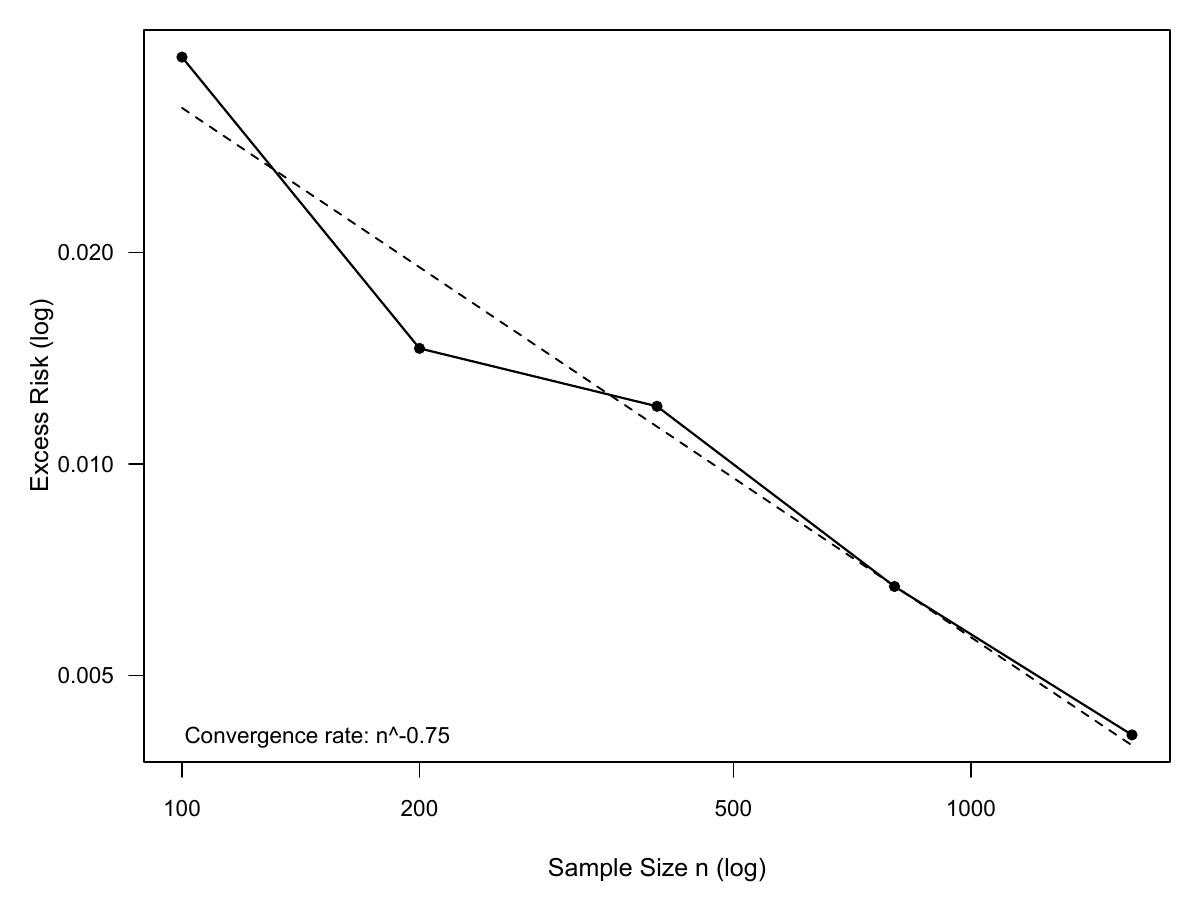}
        \caption*{(a)Multi-logistic regression with Group lasso}
    \end{subfigure}
   \hfill
    \begin{subfigure}[b]{0.48\linewidth}
        \includegraphics[width=\linewidth]{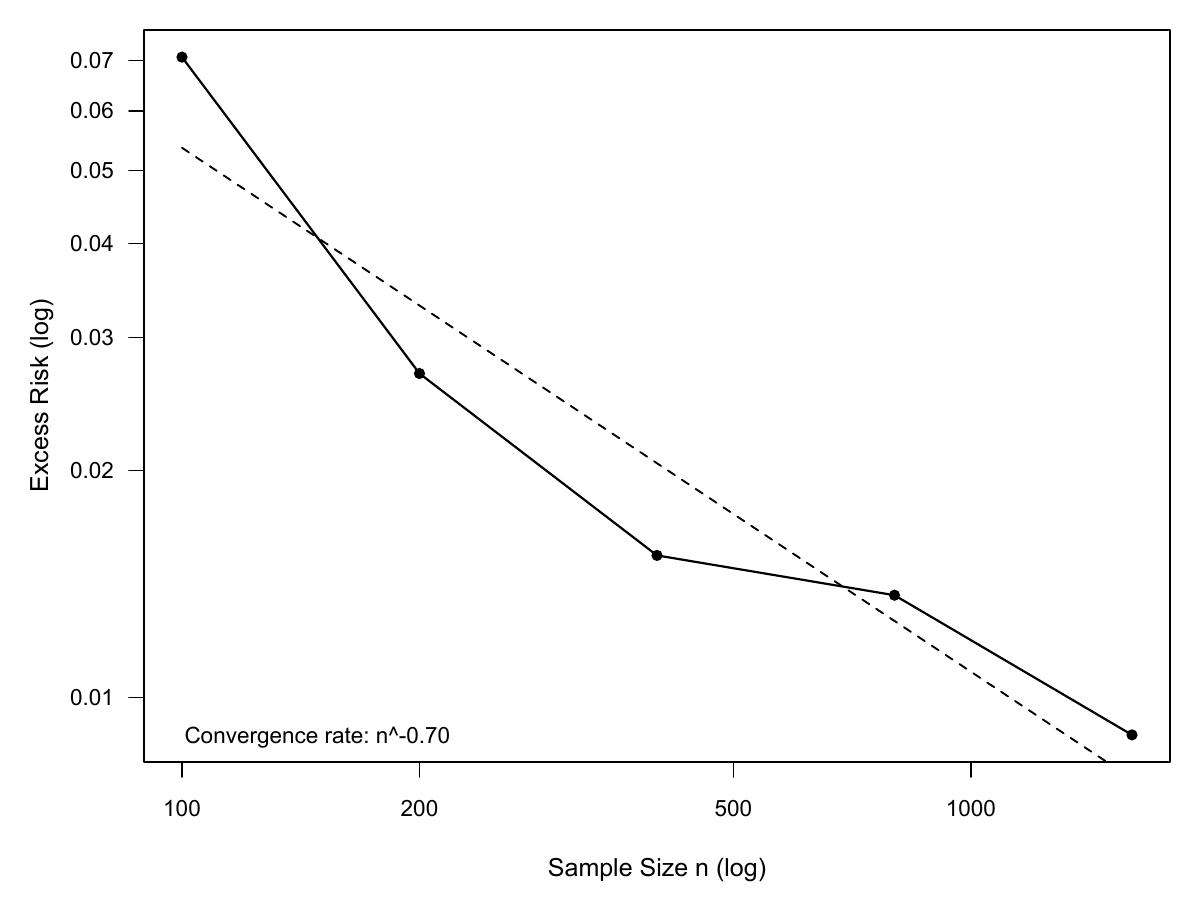}
        \caption*{(b)Poisson regression with Group lasso}
    \end{subfigure}
  \caption{Excess risk convergence rate for GLM models.}
         \label{fig:excess_risk}
    \end{figure}

We vary the training sample size $n \in \{100,200,400,800,1600\}$ while keeping a fixed large test set ($N_{\mbox{test}}=1000$) to approximate the expected risk. Figure \ref{fig:excess_risk} plots the average practical excess risk over 20 replications against the sample size on a log-log scale. The empirical results demonstrate a clear polynomial decay trend. Notably, the observed slope is approximately $-0.70$ and $-0.75$, which is slightly flatter than the oracle rate of $-1$. This deviation is theoretically expected and consistent with Remark \ref{rmk:3}. As discussed, the practical excess risk is upper-bounded by $\epsilon_n + O(1/n)$. Since the factor estimation error $\epsilon_n$ typically converges at a slower rate compared to the parametric estimation error $O(1/n)$, the overall convergence is dominated by the factor recovery quality in the finite-sample regime. Thus, the numerical results provide strong empirical support for our theoretical decomposition, confirming that factor approximation imposes a tangible, albeit manageable, cost on prediction accuracy.

\section{Real data analysis}
\label{real}

\subsection{3Source data}
\label{3Source}
The 3Sources dataset is a multi-view text dataset collected from three well-known online news providers: \textit{BBC}, \textit{Reuters}, and \textit{The Guardian}. This dataset is designed to exhibit several important characteristics of multi-view learning problems. It comprises a total of 948 news articles, covering 416 unique news events reported during the period from February to April 2009. Among these, 169 stories were reported by all three sources, 194 by two sources, and 53 appeared in only one source. Each story was manually labeled with one topical category: \textit{business}, \textit{entertainment}, \textit{health}, \textit{politics}, \textit{sport}, and \textit{technology}. These labels generally align with the section headers used by the respective news organizations.

For our analysis, we selected the 169 news stories that were jointly reported by all three sources, ensuring complete multi-view coverage. The view-specific document-term matrices are of sizes $169 \times 3560$ (BBC), $169 \times 3068$ (Reuters), and $169 \times 3631$ (The Guardian), respectively. Each matrix represents TF-IDF features derived from the corresponding news outlet. To reduce dimensionality and retain the most informative signals, we applied ANOVA on each view independently and selected the top 300 features with the smallest $p$-values. These reduced feature matrices were then used for subsequent multi-view learning and model fitting. In addition to the methods introduced in Section \ref{simu}, we also include results based on  single-view models fitted using Lasso for high-dimensional GLMs, denoted by their covariates BBC, Reuters and Guardian, respectively.
The results are presented in Table \ref{tab:RD-1}. As evident from the table, the most striking outcome is achieved through HHFA-GLM-APM. This approach attains the highest accuracy of 0.962, with a standard deviation of 0.030, and the lowest cardinality of 8, with a standard deviation of 1. This clearly illustrates that integrating the views from all three sources significantly enhances performance compared to using individual sources alone.

\begin{table}[htpb]
\centering
\begin{tabular}{@{}ccc@{}} %
\toprule
Methods & Accuracy (std)&MSize(std) \\
\midrule
BBC&0.778 (0.060) &63 (6)\\
Reuters&0.785 (0.067)&65 (7)\\
Guardian&0.811 (0.067)&66 (5)\\
SparseGLasso &0.838 (0.056) &126 (4)\\
HHFA-GLM-DGCCA & 0.961 (0.027) & 14 (2) \\
HHFA-GLM-APM & 0.962 (0.024) & 13 (3) \\
HHFA-GLM-LAST  & 0.954 (0.028) & 15 (3) \\
\bottomrule
\end{tabular}
\caption{Averaged accuracy and model size with corresponding standard deviations in parentheses for the 3Source dataset.}
\label{tab:RD-1}
\end{table}

\subsection{TCGA data}
We compare different methods by analyzing the TCGA breast cancer genomic data \citep{koboldt2012comprehensive}. We consider three types of genomic data on a common set of 466 tumor samples: RNA expression data for the top 17,814 variably expressed genes (selected top 500), miRNA expression data for 1,223 highly variant miRNAs (selected top 100), and DNA methylation data for 21,959 most variable probes (selected top 500). We then use the ANOVA method to screen out significant features for each type of gene expression data. The tumor samples are categorized by the classic PAM50 model \citep{parker2009supervised} into four intrinsic subtypes relevant to clinical outcomes: 81 Basal-like, 53 HER2-enriched, 210 Luminal A, and 114 Luminal B tumors. Additionally, there are 8 normal samples. We divided 70\% of the data into the training set and 30\% into the test set. Similar to section \ref{3Source}, we also include results based on single-view models, denoted by their covariates miRNA, RNA and DNA, respectively. The results are reported in Table \ref{tab:RD}. We found that HHFA-GLM-DGCCA achieved the highest accuracy, indicating that the proposed method effectively captures the shared and unique variations in multi-view data, leading to better classification results.

\begin{table}[htpb]
\centering
\begin{tabular}{@{}ccc@{}} %
\toprule
Methods & Accuracy (std)&MSize(std) \\
\midrule
miRNA&0.630 (0.031) &16 (2)\\
RNA&0.872 (0.027)&47 (7)\\
DNA&0.685 (0.032)&67 (13)\\
SparseGLasso &0.816 (0.083) &876 (98)\\
 HHFA-GLM-DGCCA  & 0.880 (0.026) & 9 (2)     \\
  HHFA-GLM-APM  & 0.877 (0.026) & 14 (7)     \\
  HHFA-GLM-LAST  & 0.876 (0.028) & 12 (1)     \\
\bottomrule
\end{tabular}
\caption{Averaged accuracy and model size with corresponding standard deviations in parentheses for the TCGA dataset}
\label{tab:RD}
\end{table}

\begin{figure}
    \centering
    \begin{subfigure}[b]{0.48\linewidth}
        \includegraphics[width=\linewidth]{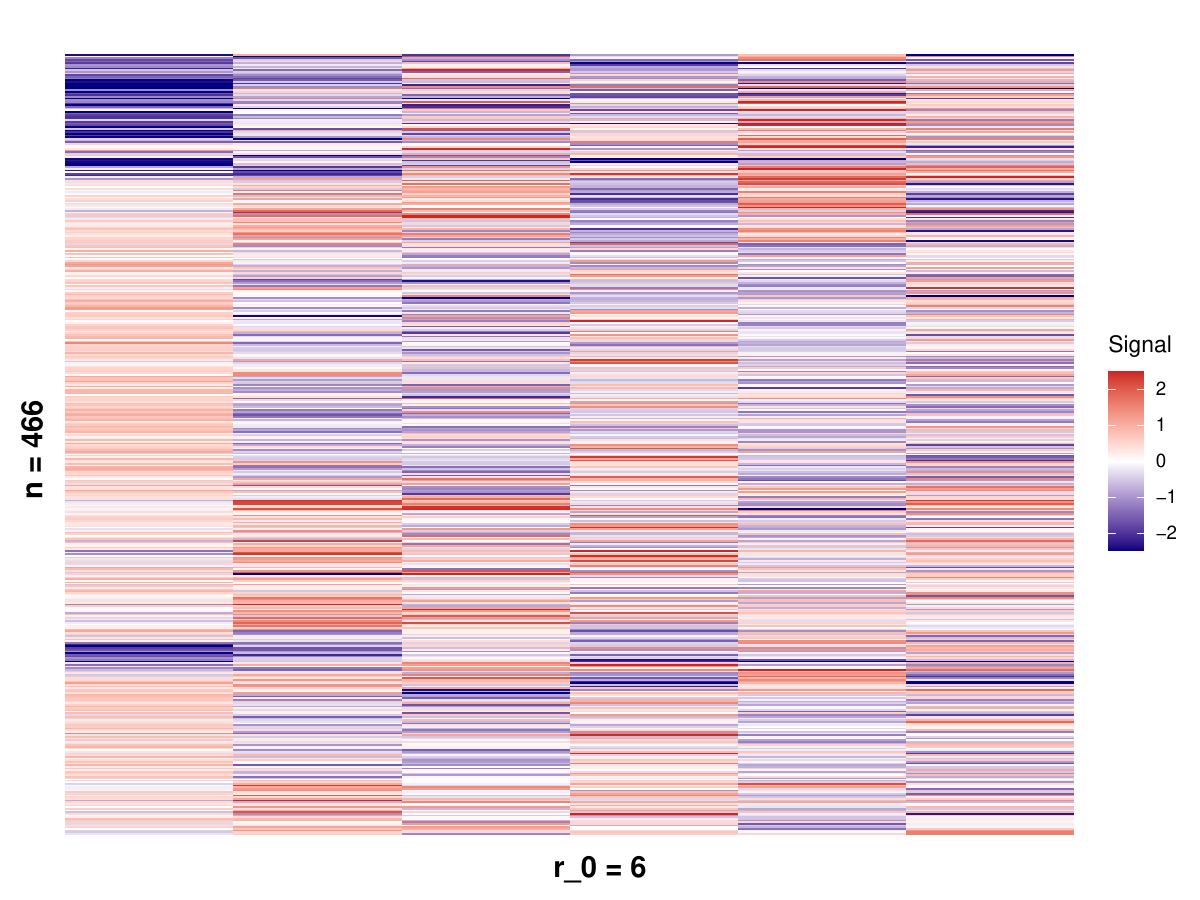}
        \caption*{(a)TCGA Data}
    \end{subfigure}
    \hfill
    \begin{subfigure}[b]{0.48\linewidth}
        \includegraphics[width=\linewidth]{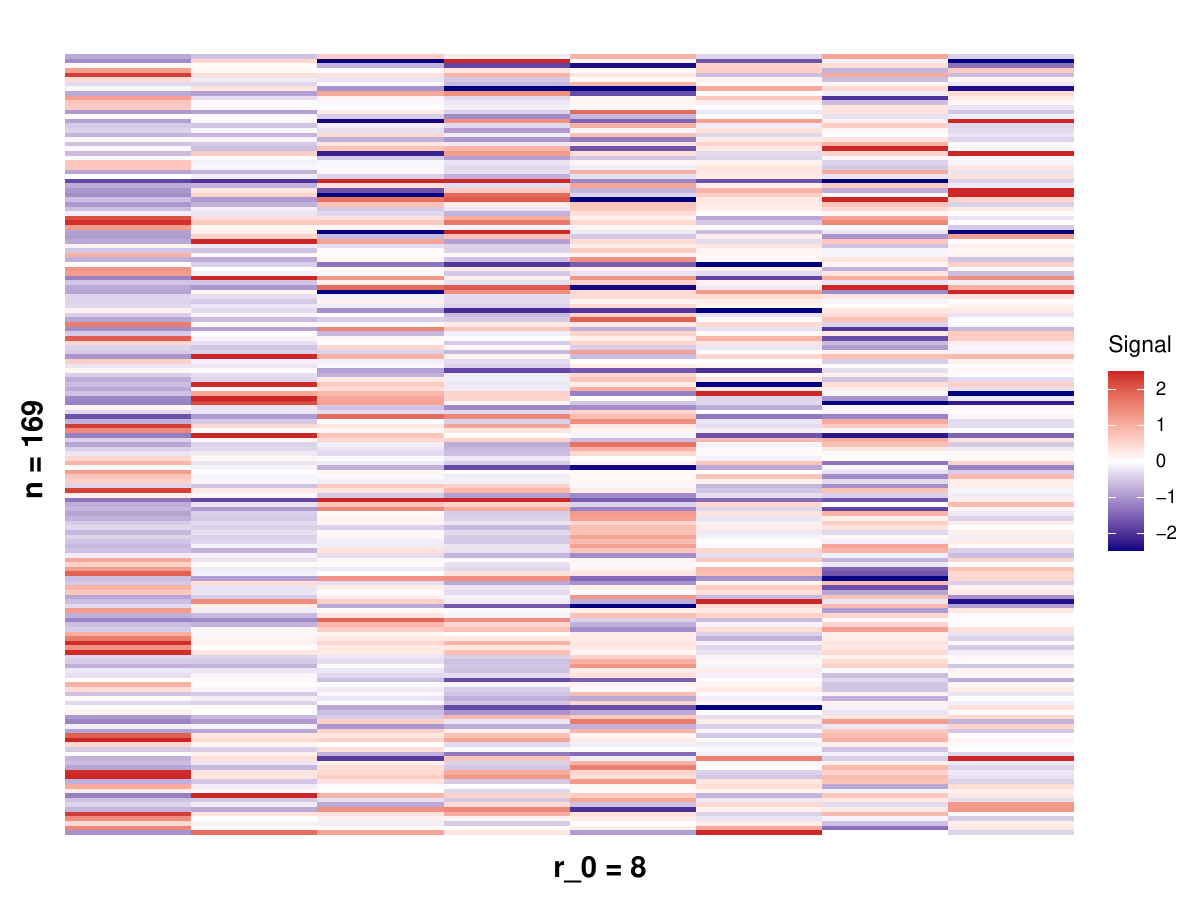}
        \caption*{(b)3Source Data}
    \end{subfigure}
    \caption{Shared factors heatmap.}
    \label{fig:heatmap}
\end{figure}

Figure \ref{fig:heatmap} presents the heatmap of the estimated shared factor matrix $\widehat{\mathbf{C}} \in \mathbb{R}^{n \times r_0}$ extracted from the real-world dataset(Figure \ref{fig:heatmap}(a) for the 3Source dataset, and Figure \ref{fig:heatmap}(b) for the TCGA dataset). In this visualization, the vertical axis represents individual samples, while the horizontal axis corresponds to the identified latent dimensions. The color intensity (red for positive, blue for negative) indicates the magnitude of the factor scores. By isolating these shared factors, we capture the underlying ``common drivers'' that simultaneously influence variation across all data views.

\section{Conclusion and Discussion}
\label{discussion}
In this paper, we have presented a comprehensive framework for multi-view learning in high dimensions. A pivotal contribution of this work is the rigorous theoretical characterization of the excess risk for group lasso penalized generalized linear models, developed within a novel bi-level latent factor regression framework. Unlike traditional approaches, our method innovatively disentangles the latent space into hierarchical layers of shared commonalities and view-specific heterogeneities. This bi-level extraction strategy not only enhances structural interpretability but also serves as the foundation for our theoretical analysis. Specifically, we established a sharp convergence bound that explicitly quantifies how the estimation error of these hierarchical factors propagates to the downstream prediction task, thereby bridging the gap between unsupervised factor recovery and supervised high-dimensional inference. Our analysis demonstrates that prediction accuracy is theoretically governed by the sum of the parametric error and the factor approximation error.

To operationalize this framework, we adapted three distinct factor recovery techniques, namely, D-GCCA, APM, and LAST, with appropriate modifications for the multi-view setting. We showed that all three methods satisfy the rigorous error bounds required for consistent downstream analysis. This flexibility underscores that our theoretical framework is not tied to a single algorithm but rather serves as a general methodology compatible with various decomposition strategies. A critical insight from our theoretical analysis is that the convergence rate is fundamentally constrained by the accuracy of latent structure recovery. Unlike standard parametric settings where the error decays at the oracle rate $O(n^{-1})$, our framework explicitly accounts for the approximation cost incurred during factor extraction. Notably, our empirical studies on both Poisson and multinomial regression tasks align closely with our theoretical bounds, confirming that factor estimation error dominates the convergence behavior in the finite-sample regime.

Several promising directions warrant future investigation. First, adapting the model to panel data would enable the capture of temporal correlations or cross-sectional dependencies. Second, the shared factor structure naturally lends itself to multi-task learning, where joint estimation of multiple responses could further leverage consensus information. Finally, investigating non-parametric or semi-parametric approaches to model the influence of latent factors would be valuable to relax linearity assumptions and capture more complex interactions between covariates and the response.

\section*{Acknowledgements}

We thank Dr. Xin Bing for the fruitful discussion. This work is supported by the National Natural Science Foundation of China (NSFC 12571310) and the Fundamental Research Funds for the Central Universities (YG2023QNA01).

\section*{Statements and Declarations}

The authors declare no competing interests.

\bibliographystyle{plainnat}
\bibliography{blockreferences}

@article{onatski2010determining,
  title={Determining the number of factors from empirical distribution of eigenvalues},
  author={Onatski, Alexei},
  journal={The Review of Economics and Statistics},
  volume={92},
  number={4},
  pages={1004--1016},
  year={2010},
  publisher={The MIT Press}
}

@book{buhlmann2011statistics,
  title     = {Statistics for High-Dimensional Data: Methods, Theory and Applications},
  author    = {B{\"u}hlmann, Peter and van de Geer, Sara},
  year      = {2011},
  publisher = {Springer},
  address   = {Heidelberg}
}

@article{fan2013large,
  title={Large covariance estimation by thresholding principal orthogonal complements},
  author={Fan, Jianqing and Liao, Yuan and Mincheva, Martina},
  journal={Journal of the Royal Statistical Society: Series B (Statistical Methodology)},
  volume={75},
  number={4},
  pages={603--680},
  year={2013},
  publisher={Wiley Online Library}
}

@article{lounici2011oracle,
  title={Oracle inequalities and optimal inference under group sparsity},
  author={Lounici, Karim and Pontil, Massimiliano and Van De Geer, Sara and Tsybakov, Alexandre B},
  journal={Annals of Statistics},
  volume={39},
  number={4},
  pages={2164--2204},
  year={2011},
  publisher={Institute of Mathematical Statistics}
}

@article{hu2025aggregated,
  title={Aggregated projection method: A new approach for group factor model},
  author={Hu, Jiaqi and Li, Ting and Wang, Xueqin},
  journal={Journal of the American Statistical Association},
  volume={120},
  number={552},
  pages={2749--2761},
  year={2025},
  publisher={Taylor \& Francis}
}

@article{mauri2025spectral,
      title={Spectral decomposition-assisted multi-study factor analysis}, 
      author={Lorenzo Mauri and Niccolò Anceschi and David B. Dunson},
      journal={arXiv Preprint arXiv:2502.14600},
      year={2025},
      eprint={2502.14600},
      archivePrefix={arXiv},
      primaryClass={stat.ME},
      url={https://arxiv.org/abs/2502.14600}, 
}

@article{mourtada2022,
  title={An improper estimator with optimal excess risk in misspecified density estimation and logistic regression},
  author={Mourtada, Jaouad and Ga{\"\i}ffas, St{\'e}phane},
  journal={Journal of Machine Learning Research},
  volume={23},
  number={31},
  pages={1--49},
  year={2022}
}

@article{blazere2014oracle,
  title={Oracle inequalities for a group lasso procedure applied to generalized linear models in high dimension},
  author={Blaz{\`e}re, M{\'e}lanie and Loubes, Jean-Michel and Gamboa, Fabrice},
  journal={IEEE Transactions on Information Theory},
  volume={60},
  number={4},
  pages={2303--2318},
  year={2014},
  publisher={IEEE}
}

@article{ouyang2023high,
  title={High-dimensional inference for generalized linear models with hidden confounding},
  author={Ouyang, Jing and Tan, Kean Ming and Xu, Gongjun},
  journal={Journal of Machine Learning Research},
  volume={24},
  number={296},
  pages={1--61},
  year={2023}
}

@article{guo2022doubly,
  title={Doubly debiased lasso: High-dimensional inference under hidden confounding},
  author={Guo, Zijian and {\'C}evid, Domagoj and B{\"u}hlmann, Peter},
  journal={Annals of Statistics},
  volume={50},
  number={3},
  pages={1320--1347},
  year={2022},
  publisher={NIH Public Access}
}

@article{sun2024decorrelating,
  title={A decorrelating and debiasing approach to simultaneous inference for high-dimensional confounded models},
  author={Sun, Yinrui and Ma, Li and Xia, Yin},
  journal={Journal of the American Statistical Association},
  volume={119},
  number={548},
  pages={2857--2868},
  year={2024},
  publisher={Taylor \& Francis}
}

@article{koboldt2012comprehensive,
  title={Comprehensive molecular portraits of human breast tumours.},
  author={Koboldt, Daniel C and Fulton, Robert S and McLellan, Michael D and Schmidt, Heather and Kalicki-Veizer, Joelle and McMichael, Joshua F and Fulton, Lucinda L and Dooling, David J and Ding, Li and Mardis, Elaine R and others},
  journal={Nature},
  volume={490},
  number={7418},
  year={2012}
}

@article{fan2024latent,
  title={Are latent factor regression and sparse regression adequate?},
  author={Fan, Jianqing and Lou, Zhipeng and Yu, Mengxin},
  journal={Journal of the American Statistical Association},
  volume={119},
  number={546},
  pages={1076--1088},
  year={2024},
  publisher={Taylor \& Francis}
}

@article{alam2024output,
  title={Output, employment, and price effects of US narrative tax changes: a factor-augmented vector autoregression approach},
  author={Alam, Masud},
  journal={Empirical Economics},
  pages={1--51},
  year={2024},
  publisher={Springer}
}

@article{shi2024enhanced,
  title={An enhanced factor model for portfolio selection in high dimensions},
  author={Shi, Fangquan and Shu, Lianjie and Gu, Xinhua},
  journal={Journal of Financial Econometrics},
  volume={22},
  number={1},
  pages={94--118},
  year={2024},
  publisher={Oxford University Press}
}

@article{fan2023bridging,
  title={Bridging factor and sparse models},
  author={Fan, Jianqing and Masini, Ricardo P and Medeiros, Marcelo C},
  journal={Annals of Statistics},
  volume={51},
  number={4},
  pages={1692--1717},
  year={2023},
  publisher={Institute of Mathematical Statistics}
}

@article{barigozzi2024fnets,
  title={FNETS: Factor-adjusted network estimation and forecasting for high-dimensional time series},
  author={Barigozzi, Matteo and Cho, Haeran and Owens, Dom},
  journal={Journal of Business \& Economic Statistics},
  volume={42},
  number={3},
  pages={890--902},
  year={2024},
  publisher={Taylor \& Francis}
}

@article{spearman1961general,
  title={``General Intelligence'' Objectively Determined and Measured.},
  author={Spearman, Charles},
  journal={Studies in Individual Differences: The Search for Intelligence},
  pages={59--73},
  year={1961},
  publisher={Appleton-Century-Crofts}
}

@article{shu2020d,
  title={D-CCA: A decomposition-based canonical correlation analysis for high-dimensional datasets},
  author={Shu, Hai and Wang, Xiao and Zhu, Hongtu},
  journal={Journal of the American Statistical Association},
  volume={115},
  number={529},
  pages={292--306},
  year={2020},
  publisher={Taylor \& Francis}
}

@article{bai2006confidence,
  title={Confidence intervals for diffusion index forecasts and inference for factor-augmented regressions},
  author={Bai, Jushan and Ng, Serena},
  journal={Econometrica},
  volume={74},
  number={4},
  pages={1133--1150},
  year={2006},
  publisher={Wiley Online Library}
}

@article{chen1986economic,
  title={Economic forces and the stock market},
  author={Chen, Naifu and Roll, Richard and Ross, Stephen A},
  journal={Journal of Business},
  pages={383--403},
  year={1986},
  publisher={JSTOR}
}

@article{zhang2023factor,
  title={Factor modeling for clustering high-dimensional time series},
  author={Zhang, Bo and Pan, Guangming and Yao, Qiwei and Zhou, Wang},
  journal={Journal of the American Statistical Association},
  volume={119},
  number={546},
  pages={1252--1263},
  year={2024},
  publisher={Taylor \& Francis}
}

@article{stock2002forecasting,
  title={Forecasting using principal components from a large number of predictors},
  author={Stock, James H and Watson, Mark W},
  journal={Journal of the American Statistical Association},
  volume={97},
  number={460},
  pages={1167--1179},
  year={2002},
  publisher={Taylor \& Francis}
}

@article{bing2024inference,
  title={Inference in high-dimensional multivariate response regression with hidden variables},
  author={Bing, Xin and Cheng, Wei and Feng, Huijie and Ning, Yang},
  journal={Journal of the American Statistical Association},
  volume={119},
  number={547},
  pages={2066--2077},
  year={2024},
  publisher={Taylor \& Francis}
}

@article{bing2020adaptive,
author = {Xin Bing and Florentina Bunea and Yang Ning and Marten Wegkamp},
title = {{Adaptive estimation in structured factor models with applications to overlapping clustering}},
volume = {48},
journal = {Annals of Statistics},
number = {4},
publisher = {Institute of Mathematical Statistics},
pages = {2055 -- 2081},
year = {2020}
}

@article{tibshirani1996regression,
  title={Regression shrinkage and selection via the lasso},
  author={Tibshirani, Robert},
  journal={Journal of the Royal Statistical Society: Series B (Statistical Methodology)},
  volume={58},
  number={1},
  pages={267--288},
  year={1996},
  publisher={Wiley Online Library}
}

@article{yuan2022double,
  title={Double-matched matrix decomposition for multi-view data},
  author={Yuan, Dongbang and Gaynanova, Irina},
  journal={Journal of Computational and Graphical Statistics},
  volume={31},
  number={4},
  pages={1114--1126},
  year={2022},
  publisher={Taylor \& Francis}
}

@article{Li2018general,
author = {Gen Li and Irina Gaynanova},
title = {{A general framework for association analysis of heterogeneous data}},
volume = {12},
journal = {The Annals of Applied Statistics},
number = {3},
publisher = {Institute of Mathematical Statistics},
pages = {1700 -- 1726},
year = {2018}
}

@article{lock2013joint,
  title={Joint and individual variation explained (JIVE) for integrated analysis of multiple data types},
  author={Lock, Eric F and Hoadley, Katherine A and Marron, James Stephen and Nobel, Andrew B},
  journal={The Annals of Applied Statistics},
  volume={7},
  number={1},
  pages={523--542},
  year={2013},
  publisher={NIH Public Access}
}

@article{kan2015multi,
  title={Multi-view discriminant analysis},
  author={Kan, Meina and Shan, Shiguang and Zhang, Haihong and Lao, Shihong and Chen, Xilin},
  journal={IEEE transactions on pattern analysis and machine intelligence},
  volume={38},
  number={1},
  pages={188--194},
  year={2015},
  publisher={IEEE}
}

@article{li2018review,
  title={A review on machine learning principles for multi-view biological data integration},
  author={Li, Yifeng and Wu, Fang-Xiang and Ngom, Alioune},
  journal={Briefings in Bioinformatics},
  volume={19},
  number={2},
  pages={325--340},
  year={2018},
  publisher={Oxford University Press}
}

@article{bing2023optimal,
  title={Optimal discriminant analysis in high-dimensional latent factor models},
  author={Bing, Xin and Wegkamp, Marten},
  journal={Annals of Statistics},
  volume={51},
  number={3},
  pages={1232--1257},
  year={2023},
  publisher={Institute of Mathematical Statistics}
}

@article{ianevski2019prediction,
  title={Prediction of drug combination effects with a minimal set of experiments},
  author={Ianevski, Aleksandr and Giri, Anil K and Gautam, Prson and Kononov, Alexander and Potdar, Swapnil and Saarela, Jani and Wennerberg, Krister and Aittokallio, Tero},
  journal={Nature Machine Intelligence},
  volume={1},
  number={12},
  pages={568--577},
  year={2019},
  publisher={Nature Publishing Group UK London}
}

@article{huang2020synthetic,
  title={Synthetic lethality as an engine for cancer drug target discovery},
  author={Huang, Alan and Garraway, Levi A and Ashworth, Alan and Weber, Barbara},
  journal={Nature Reviews Drug discovery},
  volume={19},
  number={1},
  pages={23--38},
  year={2020},
  publisher={Nature Publishing Group UK London}
}

@article{boehm2022harnessing,
  title={Harnessing multimodal data integration to advance precision oncology},
  author={Boehm, Kevin M and Khosravi, Pegah and Vanguri, Rami and Gao, Jianjiong and Shah, Sohrab P},
  journal={Nature Reviews Cancer},
  volume={22},
  number={2},
  pages={114--126},
  year={2022},
  publisher={Nature Publishing Group UK London}
}

@article{nativio2020integrated,
  title={An integrated multi-omics approach identifies epigenetic alterations associated with Alzheimer’s disease},
  author={Nativio, Raffaella and Lan, Yemin and Donahue, Greg and Sidoli, Simone and Berson, Amit and Srinivasan, Ananth R and Shcherbakova, Oksana and Amlie-Wolf, Alexandre and Nie, Ji and Cui, Xiaolong and others},
  journal={Nature Genetics},
  volume={52},
  number={10},
  pages={1024--1035},
  year={2020},
  publisher={Nature Publishing Group US New York}
}

@article{miao2021multi,
  title={Multi-omics integration in the age of million single-cell data},
  author={Miao, Zhen and Humphreys, Benjamin D and McMahon, Andrew P and Kim, Junhyong},
  journal={Nature Reviews Nephrology},
  volume={17},
  number={11},
  pages={710--724},
  year={2021},
  publisher={Nature Publishing Group UK London}
}

@article{bao2023integrative,
  title={Integrative analysis of multi-omics and imaging data with incorporation of biological information via structural Bayesian factor analysis},
  author={Bao, Jingxuan and Chang, Changgee and Zhang, Qiyiwen and Saykin, Andrew J and Shen, Li and Long, Qi and Alzheimer’s Disease Neuroimaging Initiative},
  journal={Briefings in Bioinformatics},
  volume={24},
  number={2},
  pages={1--15},
  year={2023},
  publisher={Oxford University Press}
}

@article{vincent2014sparse,
  title={Sparse group lasso and high dimensional multinomial classification},
  author={Vincent, Martin and Hansen, Niels Richard},
  journal={Computational Statistics \& Data Analysis},
  volume={71},
  pages={771--786},
  year={2014},
  publisher={Elsevier}
}

@article{parker2009supervised,
  title={Supervised risk predictor of breast cancer based on intrinsic subtypes},
  author={Parker, Joel S and Mullins, Michael and Cheang, Maggie CU and Leung, Samuel and Voduc, David and Vickery, Tammi and Davies, Sherri and Fauron, Christiane and He, Xiaping and Hu, Zhiyuan and others},
  journal={Journal of Clinical Oncology},
  volume={27},
  number={8},
  pages={1160},
  year={2009},
  publisher={American Society of Clinical Oncology}
}

@article{shu2022d,
  title={D-GCCA: decomposition-based generalized canonical correlation analysis for multi-view high-dimensional data},
  author={Shu, Hai and Qu, Zhe and Zhu, Hongtu},
  journal={Journal of Machine Learning Researc},
  volume={23},
  number={1},
  pages={7615--7678},
  year={2022},
  publisher={JMLRORG}
}

@article{lam2012,
  title={Factor modeling for high-dimensional time series: inference for the number of factors},
  author={Lam, Clifford and Yao, Qiwei},
  journal={Annals of Statistics},
  pages={694--726},
  year={2012},
  publisher={JSTOR}
}
\end{document}